\documentclass[aps,prd,preprint,titlepage,nofootinbib,superscriptaddress,longbibliography]{revtex4-2}
\usepackage[T1]{fontenc}
\usepackage{lmodern}
\usepackage[utf8]{inputenc}
\usepackage{amsmath,amssymb,amsfonts,bm}
\usepackage{mathtools}
\usepackage{graphicx}
\usepackage{xcolor}
\usepackage{booktabs}
\usepackage{hyperref}
\usepackage{microtype}
\usepackage{enumitem}
\hypersetup{colorlinks=true,linkcolor=blue,citecolor=blue,urlcolor=blue,pdftitle={LV bumblebee and Kalb-Ramond gravity models within the asymptotic safety scenario},pdfauthor={F. M. Belchior}}
\newcommand{\dd}{\mathrm{d}}

\newcommand{\vev}[1]{\langle #1\rangle}

\newcommand{\cO}{\mathcal{O}}
\definecolor{revisionred}{RGB}{0,0,0}
\ifdefined\CleanManuscript\newcommand{\revcolor}{}\else
  \newcommand{\revcolor}{\color{revisionred}}\fi
\newcommand{\rev}[1]{{\revcolor #1}}

\begin{document}

\title{Lorentz-violating bumblebee and Kalb-Ramond gravity models within the asymptotic safety scenario}

\author{F. M. Belchior}
\email{belchior@fisica.ufc.br}
\affiliation{Departamento de Física, Centro de Ciências Exatas e da Natureza (CCEN), Universidade Federal da Paraíba (UFPB), 58051-970, João Pessoa, Paraíba, Brazil}

\author{F. C. E. Lima}
\email{cleiton.estevao@ufabc.edu.br}
\affiliation{Centro de Matématica, Computação e Cognição (CMCC), Universidade Federal do ABC (UFABC), Av. dos Estados 5001, 09210-580, Santo André, São Paulo, Brazil.}

\begin{abstract}
In this work, we investigate Lorentz-violating (LV) bumblebee and Kalb-Ramond gravity within the asymptotic-safety framework. Using the functional renormalization group, we study an effective action with Einstein-Hilbert and tensor kinetic terms, symmetry-breaking potentials, and leading nonminimal curvature couplings. The one-loop gravitational flow of the massless gauge sectors yields a non-Gaussian reference fixed point. In a positive-mass expansion about the symmetric configuration, we derive the quartic beta functions and the flow of five tensor-curvature vertices. The vector quartic generates $B^2R$, while the two-form quartic generates the square of the pseudoscalar invariant. At a smooth flat vacuum, we derive the mixed metric-tensor Hessian and factor the minimal vector determinant for generic momenta. For a smooth electric two-form vacuum, we solve the neutral exterior equations and determine the restrictions on the three curvature couplings. Finally, we discuss implications for static spherical spacetimes, cosmology, gravitational-wave propagation, and phenomenological bounds.
\end{abstract}

\maketitle

\section{Introduction}

Lorentz invariance is one of the most accurately tested principles of modern physics. In a theory with gravity, a field may transform covariantly under local Lorentz transformations and still acquire a nonzero vacuum expectation value. The action retains the symmetry, while the selected vacuum breaks it spontaneously. Dynamical tensor fields can satisfy the conservation identities that generically obstruct explicit Lorentz breaking by prescribed tensors in Riemann or Riemann-Cartan spacetime~\cite{Kostelecky2004,BluhmFungKostelecky2008}. The Standard-Model Extension (SME) organizes the matter and gravitational coefficients used to test Lorentz and CPT symmetry~\cite{ColladayKostelecky1997,ColladayKostelecky1998,BaileyKostelecky2006}. Reviews and experimental bounds are given in Refs.~\cite{Bluhm2008,Tasson2016,KosteleckyRussell2011}.

The bumblebee model realizes spontaneous Lorentz breaking with a vector field $B_\mu$ whose vacuum value $b_\mu$ selects a timelike, spacelike, or null direction. Its potential fixes the norm of the vector, while its kinetic term and nonminimal Ricci coupling determine the gravitational response. Early work identified vacuum solutions and the possible photon interpretation of the Nambu-Goldstone modes~\cite{BertolamiParamos2005,BluhmKostelecky2005}. For a radial spacelike vacuum, the Schwarzschild-like solution of Casana \emph{et al.} leaves the lapse unchanged and rescales the radial metric by $1+\ell$, where $\ell=\xi b^2$. The rescaling affects light deflection, perihelion advance, and the Shapiro time delay~\cite{Casana2018}. Extensions have examined a cosmological constant, the thermodynamics of Gauss-Bonnet bumblebee black holes, and rotating shadow models~\cite{MalufNeves2021,DingChenWang2020,JhaRahaman2021}. Other realizations include metric-affine gravity~\cite{Delhom:2019wcm,Filho:2022yrk}, Lorentz-violating quadratic gravity~\cite{Alfaia:2026swy}, and a complex bumblebee~\cite{Carvalho:2026tlj}.

The Kalb-Ramond (KR) field provides a two-form realization. The antisymmetric tensor $C_{\mu\nu}$ has field strength $H_{\lambda\mu\nu}=\nabla_\lambda C_{\mu\nu}+\nabla_\mu C_{\nu\lambda}+\nabla_\nu C_{\lambda\mu}$~\cite{KalbRamond1974}. In four dimensions the free massless two-form is locally dual to a pseudoscalar~\cite{Bastianelli2005}. Potentials for $C_{\mu\nu}$ and direct curvature couplings change the dynamics underlying this duality. The tensor vacuum can have electric-type and magnetic-type components and admits independent Ricci and Weyl contractions~\cite{Altschul2010,Assuncao2019}. Exact solutions with a background KR field illustrate how the curvature couplings and vacuum conditions affect static black holes~\cite{Lessa2020,Yang2023,Liu2024}.

In four-dimensional general relativity, Newton's constant has negative mass dimension and the two-loop divergence requires a counterterm outside the Einstein-Hilbert action~\cite{GoroffSagnotti1986}. Asymptotic safety proposes a nonperturbative ultraviolet completion in which the dimensionless couplings approach a fixed point as the renormalization-group scale $k$ increases~\cite{Weinberg1979,Reuter1998,Litim2004}. A finite number of relevant directions would then fix the number of independent parameters. Reviews discuss the evidence from functional truncations and the remaining questions about the full theory~\cite{NiedermaierReuter2006,Percacci2007,ReuterSaueressig2019,Bonanno2020,Donoghue2020}. In a theory with a preferred foliation, Eichhorn, Platania, and Schiffer studied how Lorentz violation in the gravitational flow can induce Lorentz-violating gauge-field operators~\cite{EichhornPlataniaSchiffer2020}.

The aim of this paper is to bring these two lines of thought together, asking whether the bumblebee and Kalb-Ramond LV sectors can be organized consistently inside an asymptotically safe gravitational theory space.  A definitive answer would require a full functional renormalization-group (FRG) computation including metric fluctuations, ghosts, vector fluctuations, antisymmetric-tensor fluctuations, constraint modes, regulator choices, and symmetry-breaking potentials.  Such a calculation is beyond the present article and, to the best of our knowledge, is not yet available in complete form for the combined bumblebee-KR truncation.  The purpose here is to construct the effective average action, identify the relevant dimensionless couplings, derive the classical field equations needed for later projections and local fixed-point conditions. With this, we evaluate one-loop tensor contributions in two specified limits and solve the neutral electric exterior equations with all three curvature operators present.

Among the main conclusions of this work, we highlight that the asymptotic safety requirement does not by itself force the LV vacuum to vanish.  It constrains how the curvature couplings, vacuum amplitudes, and potential parameters can approach the ultraviolet. In the projected truncation, a sufficiently small smooth deformation of a regular joint fixed point admits a nearby zero of the beta functions. Membership of a trajectory in the ultraviolet critical surface is a separate stability condition.  Some LV directions may be irrelevant and therefore predicted in the infrared, while others may be relevant and require experimental input.  This distinction is important since experimental bounds on Lorentz violation are often interpreted as low-energy constraints on arbitrary coefficients.  In an asymptotically safe framework, they can instead be understood as constraints on the small set of relevant coordinates that label ultraviolet-complete RG trajectories.

This work is organized as follows.  Section \ref{S2} reviews the bumblebee and Kalb-Ramond actions, emphasizing spontaneous breaking and nonminimal curvature couplings and derives the field equations in a form suitable for background projections.  Section \ref{S3} introduces the effective average action and the FRG equation.  Section \ref{S4} develops the fixed-point analysis for the LV couplings.  Section \ref{S5} applies the running couplings to static spherical geometries.  Section \ref{S6} discusses homogeneous backgrounds and gravitational waves.  Section \ref{S7} discuss the phenomenological interpretation. Finally, Section \ref{S8} provides the final discussions. Technical details are derived in the appendices.

\section{LV models}\label{S2}

In this section, we will review some technical aspects of spontaneous Lorentz symmetry breaking and geometric consistency. The distinction between explicit and spontaneous breaking is essential. Let $e^a{}_{\mu}$ be a vierbein, $\omega_{\mu}{}^{ab}$ a spin connection, and $T^a{}_{\mu\nu}$ and $R_{\mu\nu}{}^{ab}$ the torsion and curvature.  If LV coefficients are prescribed as nondynamical tensors, the covariant conservation laws implied by the Bianchi identities are generically incompatible with the metric equations.  If the tensors are instead dynamical and settle into a vacuum, the corresponding Nambu-Goldstone and massive modes carry the missing variations.  The vacuum may break particle Lorentz symmetry while the observer-covariant description remains intact~\cite{KosteleckySamuel1989,Kostelecky2004,BluhmFungKostelecky2008}. In practical terms, this means that a LV gravitational model should be written as an ordinary generally covariant action.  The preferred tensors should arise as expectation values, $\vev{B_\mu}=b_\mu$ and $\vev{C_{\mu\nu}}=c_{\mu\nu}$, where $B_\mu$ is the bumblebee vector and $C_{\mu\nu}$ is the Kalb-Ramond two-form.  The vacuum conditions are imposed by potentials such as
\begin{align}
& V_B=\frac{\lambda_B}{2}\big(B_\mu B^\mu\mp b^2\big)^2,\\
& V_C=\frac{\lambda_C}{2}\big(C_{\mu\nu}C^{\mu\nu}\mp c^2\big)^2,
\end{align}
although Lagrange-multiplier potentials are also common.  \rev{The vector sign selects a spacelike or timelike norm. For the two-form, the sign distinguishes magnetic from electric dominance.}  \rev{At the minima of the displayed smooth potentials, $V_B=V_C=0$ and their first derivatives vanish. A Lagrange multiplier can instead have a nonzero on-shell value. We use signature $(-,+,+,+)$, $\epsilon_{0123}=+\sqrt{-g}$, $\tilde C^{\mu\nu}=\epsilon^{\mu\nu\rho\sigma}C_{\rho\sigma}/2$, and $R^\rho{}_{\sigma\mu\nu}=\partial_\mu\Gamma^\rho_{\nu\sigma}-\partial_\nu\Gamma^\rho_{\mu\sigma}+\cdots$.} The tensor vacua may be decomposed with respect to a unit time-like vector $u^\mu$ as
\begin{align}
 c_{\mu\nu}=2u_{[\mu}e_{\nu]}\rev{-\epsilon_{\mu\nu\alpha\beta}}u^\alpha m^\beta,
\end{align}
\rev{where $e_\mu=c_{\mu\nu}u^\nu$, $m_\mu=\tilde c_{\mu\nu}u^\nu$, and $e_\mu u^\mu=m_\mu u^\mu=0$.}  The two independent invariants are
\begin{align}
  \rev{I_C=c_{\mu\nu}}c^{\mu\nu}=2(m^2-e^2),
\end{align}
and
\begin{align}
 Y_C=c_{\mu\nu}\tilde c^{\mu\nu}=-4 e_\mu m^\mu.   
\end{align}
Static electric ans\"atze select a single two-form plane~\cite{Yang2023}, while a general configuration can have both invariants~\cite{Altschul2010}.  The bumblebee sector has only the invariant $b_\mu b^\mu$, but its causal character also matters.  Time-like and radial space-like vacua lead to different metric branches.

\subsection{Bumblebee gravity}

We use the Ricci-coupled bumblebee action of Refs.~\cite{BluhmFungKostelecky2008,Casana2018}, with an explicit kinetic normalization $Z_B$.
\begin{widetext}
\begin{align}
S_B=\int \dd^4x\sqrt{-g}\left[\frac{1}{2\kappa}(R-2\Lambda)
+\frac{\xi_B}{2\kappa}B^\mu B^\nu R_{\mu\nu}
-\frac{Z_B}{4}B_{\mu\nu}B^{\mu\nu}-V_B(B_\mu B^\mu\mp b^2)\right]+S_{\rm m},
\label{bumblebee_action}
\end{align}
\end{widetext}
where $\kappa=8\pi G$, $B_{\mu\nu}=\nabla_\mu B_\nu-\nabla_\nu B_\mu$, and $\xi_B$ has mass dimension $-2$ if $B_\mu$ is assigned its canonical mass dimension.  Many classical papers use instead the dimensionless product
$\ell_B=\xi_B b^2$, which is the combination entering the Schwarzschild-like solution.  The Ricci coupling is part of the minimal gravitational SME at mass dimension four after the vacuum value is inserted.  For a frozen vacuum one obtains an effective coefficient
\begin{align}
  s^{\mu\nu}_{B}=\xi_B\left(b^\mu b^\nu-\frac14 \rev{g^{\mu\nu} b_\alpha b^\alpha}\right),
\end{align}
up to trace terms that can be absorbed into a redefinition of Newton's constant and the cosmological constant.  The traceless part is the one directly probed by post-Newtonian tests~\cite{BaileyKostelecky2006}.

Varying Eq. \eqref{bumblebee_action} with respect to $B_\mu$ gives
\begin{align}
  Z_B\nabla_\mu B^{\mu\nu}=2V_B'B^\nu-\frac{\xi_B}{\kappa}B_\mu R^{\mu\nu},
  \label{B_eq}
\end{align}
where a prime denotes differentiation with respect to $X_B=B_\mu B^\mu\mp b^2$.  \rev{Here and below the curvature and tensor equations assume no direct coupling of $S_{\rm m}$ to $B_\mu$ or $C_{\mu\nu}$. In a vacuum configuration} with $B_{\mu\nu}=0$ and $V_B'=0$, this equation imposes the algebraic condition $B_\mu R^{\mu\nu}=0$ unless $\xi_B=0$.  This is the origin of the strong restrictions found in exact bumblebee black holes.  A radial vacuum can be compatible with a Schwarzschild-like spacetime because the modified Einstein equations rearrange the radial curvature components.

The Einstein equation derived from Eq. \eqref{bumblebee_action} may be written as
\begin{align}
  G_{\mu\nu}+\Lambda g_{\mu\nu}=\kappa T_{\mu\nu}^{\rm m}+\kappa T_{\mu\nu}^{B}+\xi_B U_{\mu\nu}^{B},
  \label{einstein_B}
\end{align}
where
\begin{align}
T_{\mu\nu}^{B}=&Z_B\left(B_{\mu\alpha}B_\nu{}^\alpha-\frac14 g_{\mu\nu}B_{\alpha\beta}B^{\alpha\beta}\right)
-g_{\mu\nu}V_B+2V_B'B_\mu B_\nu,
\end{align}
and the nonminimal contribution is
\begin{align}
U_{\mu\nu}^{B}=&\frac12 g_{\mu\nu}B^\alpha B^\beta R_{\alpha\beta}
-B_\mu B^\alpha R_{\alpha\nu}-B_\nu B^\alpha R_{\alpha\mu}
+\frac12\nabla_\alpha\nabla_\mu(B^\alpha B_\nu)
+\frac12\nabla_\alpha\nabla_\nu(B^\alpha B_\mu)\nonumber\\
&-\frac12\Box(B_\mu B_\nu)-\frac12 g_{\mu\nu}\nabla_\alpha\nabla_\beta(B^\alpha B^\beta).
\label{UB}
\end{align}
This form makes it explicit that even a constant norm $B_\mu B^\mu=\pm b^2$ does not eliminate all derivative terms, because covariant derivatives act on the tensor orientation.  In backgrounds where the vacuum is covariantly constant, Eq. \eqref{UB} reduces to a purely algebraic curvature deformation.

The covariant divergence of Eq. \eqref{einstein_B} is consistent with the bumblebee equation \eqref{B_eq}.  Indeed, the Bianchi identity implies
\begin{align}
 \nabla^\mu\left(\kappa T_{\mu\nu}^{B}+\xi_B U_{\mu\nu}^{B}\right)=0,
\end{align}
after using the vector equation of motion.  This is the local expression of the spontaneous-breaking consistency mentioned above.  If $B_\mu$ were frozen by hand without its equation of motion, the same cancellation would generally fail.

For a static spherical line element
\begin{align}
  \dd s^2=-A(r)\dd t^2+B(r)\dd r^2+r^2\dd\Omega^2,
\end{align}
and a radial vacuum $b_\mu=(0,b_r(r),0,0)$ satisfying $b_\mu b^\mu=b^2$, \rev{one obtains $b_r(r)=\pm |b|\sqrt{B(r)}$ in the static exterior.}  When $B_{\mu\nu}=0$, $V_B=V_B'=0$, and $\Lambda=0$, the Schwarzschild-like branch of Ref.~\cite{Casana2018} has
\begin{align}
A(r)=1-\frac{2G M}{r},
\label{casana_solution}
\end{align}
and
\begin{align}
B(r)=\frac{1+\ell_B}{1-2GM/r}    
\end{align}
where $\ell_B=\xi_B b^2$.  This solution will be used below as the infrared endpoint of an RG-improved geometry.  It is important to highlight that this solution is not the most general bumblebee solution, but it captures the leading weak-field effect of a radial LV vacuum. \rev{Lorentzian signature in the exterior requires $1+\ell_B>0$. On this branch $R^t{}_t=R^r{}_r=0$ and $R^\theta{}_\theta=R^\phi{}_\phi=\ell_B/[(1+\ell_B)r^2]$, in accord with Eq.~\eqref{B_eq}.}

In the metric-affine formulation, the independent connection leads to different exterior solutions and observables~\cite{Delhom:2019wcm,Filho:2022yrk}. Studies of these branches address lensing and shadows~\cite{Gao:2024ejs}, accretion and particle propagation~\cite{Lambiase:2023zeo}, quasinormal modes and Hawking radiation~\cite{Jha:2023vhn}, and rotating black-hole shadows~\cite{Nascimento:2026rho}.

\subsection{Kalb-Ramond gravity}

The Kalb-Ramond sector is described by an antisymmetric field $C_{\mu\nu}=-C_{\nu\mu}$ and field strength $H_{\lambda\mu\nu}=3\nabla_{[\lambda}C_{\mu\nu]}$.
We use the parity-even, leading curvature couplings of the antisymmetric-tensor gravitational sector~\cite{Altschul2010}.
\begin{widetext}
\begin{align}
S_C=\int \dd^4x\sqrt{-g}\Bigg[&\frac{1}{2\kappa}(R-2\Lambda)
-\frac{Z_C}{12}H_{\lambda\mu\nu}H^{\lambda\mu\nu}
-V_C(C_{\mu\nu}C^{\mu\nu}\mp c^2,Y_C)\nonumber\\
&+\frac{1}{2\kappa}\left(\xi_1 C^{\mu\alpha}C^\nu{}_{\alpha}R_{\mu\nu}
+\xi_2 C^{\mu\nu}C^{\alpha\beta}R_{\mu\nu\alpha\beta}
+\xi_3 C_{\mu\nu}C^{\mu\nu}R\right)\Bigg]+S_{\rm m}.
\label{KR_action}
\end{align}
\end{widetext}
The three couplings are not all independent on every background.  The $\xi_3$ operator contains a trace contribution that renormalizes the Einstein-Hilbert term after $C_{\mu\nu}$ is replaced by $c_{\mu\nu}$.  The $\xi_1$ and $\xi_2$ operators project onto Ricci and Riemann components, respectively. The radial dependence of a black-hole deformation depends on the field equations and the chosen branch. A $1/r^2$ term does not follow from the $\xi_2$ operator alone. With the covariant components $C_{\mu\nu}$ taken as independent, the KR field equation is
\begin{align}
 \frac{Z_C}{2}\nabla_\lambda H^{\lambda\mu\nu}=2V_{C,X}C^{\mu\nu}+2V_{C,Y}\tilde C^{\mu\nu}-\frac{1}{2\kappa}\mathcal{J}^{\mu\nu}_{\rm curv}.
 \label{KR_eom}
\end{align}
Here $X_C=C_{\alpha\beta}C^{\alpha\beta}\mp c^2$, $Y_C=C_{\alpha\beta}\tilde C^{\alpha\beta}$, and the curvature variation is
\begin{align}
 \mathcal{J}^{\mu\nu}_{\rm curv}
 &=\xi_1\big(R^\mu{}_\alpha C^{\alpha\nu}-R^\nu{}_\alpha C^{\alpha\mu}\big)
 +2\xi_2R^{\mu\nu}{}_{\alpha\beta}C^{\alpha\beta}
 +2\xi_3 R C^{\mu\nu}. \label{KR_current}
\end{align}
The variation of $-\tfrac{Z_C}{12}H^2$ gives $\tfrac{Z_C}{2}\nabla_\lambda H^{\lambda\mu\nu}$ when both antisymmetric index orders are summed. In a vacuum with $H=0$ and $V_{C,X}=V_{C,Y}=0$, the two-form equation requires $\mathcal J^{\mu\nu}_{\rm curv}=0$.

Let us discuss the metric variation of the Kalb-Ramond sector. In this case, the minimal KR stress tensor is
\begin{align}
T_{\mu\nu}^{C,\rm min}=\frac{Z_C}{2}H_{\mu\alpha\beta}H_\nu{}^{\alpha\beta}
-\frac{Z_C}{12}g_{\mu\nu}H_{\alpha\beta\gamma}H^{\alpha\beta\gamma}
-g_{\mu\nu}V_C+4V_{C,X}C_{\mu\alpha}C_\nu{}^\alpha\rev{+g_{\mu\nu}Y_C V_{C,Y}}.
\end{align}
\rev{The last term follows from $\delta Y_C=\tfrac12Y_C g_{\mu\nu}\delta g^{\mu\nu}$ at fixed $C_{\mu\nu}$. The nonminimal terms generate a longer expression.}  For later use it is better to define them through the variational tensor
\begin{align}
  U_{\mu\nu}^{C,i}=\rev{-\frac{2\kappa}{\sqrt{-g}}\frac{\delta}{\delta g^{\mu\nu}}\int\dd^4x\,\sqrt{-g}\,\mathcal{O}_{C,i}},
\end{align}
after identifying
\begin{align}
\mathcal{O}_{C,1}&=\frac{\xi_1}{2\kappa} C^{\mu\alpha}C^\nu{}_{\alpha}R_{\mu\nu},\nonumber\\
\mathcal{O}_{C,2}&=\frac{\xi_2}{2\kappa} C^{\mu\nu}C^{\alpha\beta}R_{\mu\nu\alpha\beta},\nonumber\\
\mathcal{O}_{C,3}&=\frac{\xi_3}{2\kappa} C_{\mu\nu}C^{\mu\nu}R.
\end{align}
The Einstein equation is then
\begin{align}
G_{\mu\nu}+\Lambda g_{\mu\nu}=\kappa T_{\mu\nu}^{\rm m}+\kappa T_{\mu\nu}^{C,\rm min}+\sum_{i=1}^{3}U_{\mu\nu}^{C,i}.
\end{align}
When the KR field is in its vacuum, the derivative terms are controlled by covariant derivatives of $c_{\mu\nu}c_{\alpha\beta}$. For example, writing $I=C_{\alpha\beta}C^{\alpha\beta}$ and $P_{\mu\nu}=C_{\mu\alpha}C_\nu{}^\alpha$, the scalar-curvature term gives $U_{\mu\nu}^{C,3}=-\xi_3[I G_{\mu\nu}+(g_{\mu\nu}\Box-\nabla_\mu\nabla_\nu)I+2R P_{\mu\nu}]$. Even a constant on-shell norm must be varied before evaluating the metric equation. In a homogeneous and isotropic universe, a single fixed spatial two-form would break isotropy.  There are two common ways around this.  The first is to assume a homogeneous pseudoscalar dual in the free, gauge-invariant massless limit.  The second is to use a triad or ensemble of two-forms whose average stress tensor is isotropic.  For black holes, by contrast, spherical symmetry permits an electric-type ansatz $c_{tr}(r)\neq 0$, provided its norm is fixed by the metric, or a magnetic-type ansatz proportional to $\sin\theta\,\dd\theta\wedge \dd\phi$. For a purely electric vacuum with $I_C=-c^2$, $c_{tr}=\pm |c|\sqrt{AB/2}$ and $H=0$. A magnetic ansatz $c_{\theta\phi}=p(r)\sin\theta$ has $I_C=2p^2/r^4$ and $H_{r\theta\phi}=p^{\prime}\sin\theta$. A nonzero constant magnetic norm therefore requires $H\ne0$ on an interval.

To finalize this section, it is interesting to discuss the relation to the gravitational SME. At energies below any propagating massive normal excitations, the vacuum contributions of both sectors can be matched to effective background coefficients multiplying curvature. The leading curvature part takes the minimal gravitational SME form~\cite{Kostelecky2004,BaileyKostelecky2006}
\begin{align}
  S_{\rm LV}^{\rm eff}=\frac{1}{2\kappa}\int \dd^4x\sqrt{-g}\left[-u R+s^{\mu\nu}R^T_{\mu\nu}+t^{\kappa\lambda\mu\nu}C_{\kappa\lambda\mu\nu}\right],
\end{align}
where $R^T_{\mu\nu}$ is the traceless Ricci tensor and $C_{\kappa\lambda\mu\nu}$ is the Weyl tensor.  The bumblebee vacuum contributes dominantly to $s^{\mu\nu}$, while the KR vacuum can generate both $s^{\mu\nu}$ and Weyl-type $t^{\kappa\lambda\mu\nu}$ coefficients.  The Weyl contraction illustrates how $t^{\kappa\lambda\mu\nu}$ can arise in a tensor action. Its observational role is subject to the minimal gravitational SME's ``$t$ puzzle''~\cite{Bonder2015}. In particular, the KR contribution to $s^{\mu\nu}$ is $(\xi_1+2\xi_2)(P^{\mu\nu}-g^{\mu\nu}I/4)$ on the vacuum, as follows from Appendix~\ref{projectors}. This low-energy map is important for phenomenology, but it should not be confused with the ultraviolet theory space.  In the FRG analysis the coefficients $u$, $s^{\mu\nu}$, and $t^{\kappa\lambda\mu\nu}$ are not fixed numbers.  They are composites of running couplings, wave-function factors, and order parameters.  The observable coefficients are their values after the RG trajectory has crossed over from the fixed-point regime to the classical regime.

\section{Effective average action and asymptotic safety}\label{S3}

In this section, we will discuss the basic ideas of asymptotically safe gravity. As mentioned before, General Relativity is perturbatively nonrenormalizable due to the negative mass dimension of Newton's constant. In the asymptotic safety scenario, a non-Gaussian fixed point with finitely many relevant directions specifies the ultraviolet limit of the flow. Experiment fixes the corresponding relevant parameters, while the remaining couplings are determined by requiring the trajectory to approach the fixed point~\cite{Weinberg1979,ReuterSaueressig2019}. Gravity-matter truncations exhibit fixed points for ranges of scalar, fermion, and vector content~\cite{Dona2014,Eichhorn2019}. Related studies use induced interactions to test the weak-gravity bound and the viability of axion-like particles, vector dark matter, and neutrino-mass mechanisms~\cite{deBrito:2021pyi,deBrito:2021akp,deBrito:2023ydd,deBrito:2025ges}. A fixed point for the interacting bumblebee and KR sectors considered here requires its own coupled calculation. We formulate the flow with a covariant background-field regulator. The regulator distinguishes the background metric from its fluctuation at finite $k$, so establishing background independence also requires controlling the associated split Ward identities~\cite{Reuter1998,ManriqueReuter2010}. In the present theory, Lorentz breaking arises through tensor vacuum expectation values of a covariant action. The gravitational fixed point and the tensor vacuum must be checked within that theory space.

In technical terms, the central object in this framework is the effective average action \(\Gamma_k\), which depends on a momentum scale \(k\) and interpolates between the classical action in the infrared and the full quantum effective action in the ultraviolet. The effective average action \(\Gamma_k\) interpolates between a microscopic description at large \(k\) and the ordinary quantum effective action as \(k\to0\). Its scale dependence is governed by the Wetterich equation and its gravitational extension~\cite{Wetterich1993,Reuter1998}
\begin{align}
\label{eFRGE}
\partial_k \Gamma_k=\frac{1}{2}\,\mathrm{STr}\left[\left(\Gamma_k^{(2)} + \mathcal{R}_k
\right)^{-1}\partial_k \mathcal{R}_k\right],
\end{align}
where \(\Gamma_k^{(2)}\) denotes the Hessian of the effective average action, \(\mathcal{R}_k\) is an infrared regulator, and the supertrace includes a minus sign for fermionic fields and ghost contributions. With an explicit diffeomorphism-ghost trace, Eq.~\eqref{eFRGE} takes the form
\begin{align}
\partial_t\Gamma_k=\frac12\mathrm{Tr}\left[\left(\Gamma_k^{(2)}+\mathcal{R}_k\right)^{-1}\partial_t\mathcal{R}_k\right]
  -\mathrm{Tr}\left[\left(\mathcal{M}_{\rm gh}+\mathcal{R}^{\rm gh}_k\right)^{-1}\partial_t\mathcal{R}^{\rm gh}_k\right],
  \label{eFRGE2}
\end{align}
where $t=\ln(k/k_0)$, $\Gamma_k^{(2)}$ is the bosonic Hessian in this split trace, $\mathcal{R}_k$ is an infrared regulator, and $\mathcal{M}_{\rm gh}$ is the complex Faddeev-Popov ghost operator. The general form is $\tfrac12\mathrm{STr}[(\Gamma_k^{(2)}+\mathcal R_k)^{-1}\partial_t\mathcal R_k]$, with the complete graded Hessian and all constraint or reducibility contributions appropriate to the chosen formulation. In this truncation, the split-symmetry identities remain to be solved and numerical threshold coefficients can depend on the regulator and gauge.

Asymptotic safety requires a non-Gaussian fixed point for the dimensionless couplings, $\partial_t g_i=\beta_i(g_j)$ and $\beta_i(g_j^*)=0$, with a finite number of ultraviolet-attractive directions.  In the Einstein-Hilbert truncation one defines
\begin{align}
  g(k)=G_k k^2,
  \qquad
  \lambda(k)=\frac{\Lambda_k}{k^2}.
\end{align}
Calculations in the Einstein-Hilbert and higher-curvature truncations give evidence for a fixed point with $g_*\neq0$ and $\lambda_*\neq0$~\cite{Reuter1998,Litim2004,CodelloPercacciRahmede2008,Falls2012}. Its location and stability can depend on the field parametrization, truncation, and choice of gravitational theory space~\cite{DeBrito:2018hur,deBrito:2020xhy,Bonanno2020}. The present question is how the LV tensor sectors are accommodated in this framework.

Now, let us discuss the main techniques used to evaluate and solve
\(\eqref{eFRGE}\) in practice. Firstly, To handle gauge invariance in gravity and gauge theories, we employ the background field method, namely
$\phi = \bar \phi + \varphi$, where \(\bar \phi\) is a fixed background and \(\varphi\) represents quantum fluctuations. This allows the introduction of a covariant regulator \(\mathcal R_k(-\bar\nabla^2)\) and preserves background gauge invariance. For gravity $g_{\mu\nu} = \bar g_{\mu\nu} + h_{\mu\nu}$, with \(\bar g_{\mu\nu}\) typically chosen as a maximally symmetric space, e.g.,\(S^4\) or \(\mathbb{R}^4\). The FRGE is an infinite-dimensional equation. In practice, one makes a truncation of the effective average action:
\begin{align}
\Gamma_k[\phi] \approx \sum_i g_i(k) \mathcal O_i[\phi],
\end{align}
where \(\mathcal O_i[\phi]\) are operators constructed from the fields and background metric, and \(g_i(k)\) are scale-dependent couplings. In practical terms, the most common truncations include
Einstein-Hilbert truncation (\(g_i(k) = \{G_k, \Lambda_k\}\)),
\(f(R)\) truncation (\(g_i(k) = \{a_n(k)\}\)) for a polynomial expansion \(f_k(R) = \sum_n a_n(k) R^n\), and matter couplings scale-dependent kinetic terms, potentials, or higher-derivative operators. For the metric Hessian, the York decomposition organizes fluctuations into transverse-traceless, vector, and scalar components~\cite{York1973,CodelloPercacciRahmede2008}. We use the form
\begin{align}
h_{\mu\nu} = h_{\mu\nu}^{\text{TT}} + \bar\nabla_\mu \xi_\nu + \bar\nabla_\nu \xi_\mu + \bar\nabla_\mu \bar\nabla_\nu \sigma + \bar g_{\mu\nu} \phi,
\end{align}
where \(h_{\mu\nu}^{\text{TT}}\) is transverse-traceless, \(\xi_\mu\) is a transverse vector, and \(\phi, \sigma\) are scalars. This simplifies the evaluation of traces in the FRGE. A regulator \(\mathcal R_k\) is inserted to suppress low-momentum modes
$\mathcal O \to \mathcal O + \mathcal R_k(\mathcal O)$. In this case,
the optimized regulator \(R_k(z) = (k^2 - z) \theta(k^2 - z)\) suppresses infrared modes with \(z<k^2\) and vanishes above the cutoff~\cite{Litim2001}. Functional traces can be evaluated using spectral methods or the heat-kernel expansion for Laplace-type operators~\cite{CodelloPercacciRahmede2008,Vassilevich2003}
\begin{align}
\mathrm{Tr}\, f(-\bar\nabla^2) = \frac{1}{(4\pi)^2} \int d^4x \sqrt{\bar g} \sum_{n=0}^\infty Q_{2-n}[f]\, a_n(-\bar\nabla^2),
\end{align}
where \(a_n\) are Seeley-DeWitt coefficients and
\begin{align}
Q_n[f] = \frac{1}{\Gamma(n)} \int_0^\infty dz\, z^{n-1} f(z).
\end{align}
On maximally symmetric backgrounds, the curvature dependence simplifies, allowing closed-form evaluation of the traces for typical truncations. After computing the traces, the FRGE is projected onto the operators in the
truncation $\partial_t g_i(k) = \beta_i(\{g_j(k)\})$.
For example, in the Einstein-Hilbert truncation, one finds
\begin{align}
\beta_{G} = \partial_t G_k, \quad \beta_{\Lambda} = \partial_t \Lambda_k.
\end{align}
In \(f(R)\) truncations, one obtains a functional differential equation for \(f_k(R)\) given by
\begin{align}
\partial_t f_k(R) = \mathcal F[f_k(R), f_k'(R), f_k''(R); k].
\end{align}

Fixed points \(g_i^*\) satisfy \(\beta_i(g_j^*) = 0\). Linearizing the flow near a fixed point gives the stability matrix:
\begin{align}
M_{ij} = \left.\frac{\partial \beta_i}{\partial g_j}\right|_{g^*}, 
\quad \theta_i = -\text{eigenvalues of } M_{ij},
\end{align}
where \(\theta_i\) are the critical exponents. Relevant directions correspond to \(\text{Re}(\theta_i) > 0\) and define the UV critical surface. Therefore, as we discussed, the FRGE is evaluated in practice using a combination of background field method to preserve gauge invariance, truncation of the effective action to a finite set of operators, decomposition of fluctuations into irreducible components, insertion of a suitable IR regulator, Heat-kernel or spectral evaluation of functional traces, projection onto couplings to obtain beta functions, and fixed-point and stability analysis. All these techniques provide us with a systematic framework to explore asymptotic safety in gravity and gravity-matter systems, including extensions with higher-curvature operators or additional fields.

\subsection{Scale-dependent truncation}

We use the following effective average action
\begin{align}
\Gamma_k=&\int \dd^4x\sqrt{g}\Bigg[-\frac{1}{16\pi G_k}(R-2\Lambda_k)+\frac{Z_{B,k}}{4}B_{\mu\nu}B^{\mu\nu}+V_{B,k}(\rev{B^2-\rho_{B,k}})\nonumber\\
+&\frac{Z_{C,k}}{12}H_{\lambda\mu\nu}H^{\lambda\mu\nu}+V_{C,k}(\rev{C^2-\rho_{C,k}},Y_C)-\frac{1}{16\pi G_k}\Big(\bar\xi_{B,k}B^\mu B^\nu R_{\mu\nu}
\rev{+\bar\xi_{B0,k} B_\mu B^\mu R}\nonumber\\
+&\bar\xi_{1,k} C^{\mu\alpha}C^\nu{}_{\alpha}R_{\mu\nu}+\bar\xi_{2,k}C^{\mu\nu}C^{\alpha\beta}R_{\mu\nu\alpha\beta}
+\bar\xi_{3,k}C_{\mu\nu}C^{\mu\nu}R\Big)\Bigg]
+\Gamma_{k}^{\rm gf}+\Gamma_{k}^{\rm gh}.
\label{truncation}
\end{align}
The sign has been written in Euclidean convention for the FRG; \rev{the phenomenology uses the Lorentzian actions in Sec.~\ref{S2}. Here $\rho_{B,k}$ and $\rho_{C,k}$ denote the chosen invariant values, with Lorentzian magnitudes $b_k^2$ and $c_k^2$. A timelike Lorentzian order parameter requires a corresponding continuation of its temporal component.}  The barred curvature couplings have mass dimension $-2$ for canonically normalized tensor fields.  Their dimensionless forms are
$\chi_B=k^2\bar\xi_{B,k}$, $\chi_{B0}=k^2\bar\xi_{B0,k}$, and $\chi_i=k^2\bar\xi_{i,k}$, with $i=1,2,3$. When the tensor fields sit in their vacua, the combinations more directly connected to observation are $\ell_B(k)=\bar\xi_{B,k} b_k^2$ and
$\ell_i(k)=\bar\xi_{i,k} c_k^2$. The two sets are related by the running order parameters $b_k^2/k^2$ and $c_k^2/k^2$.  This distinction matters in the ultraviolet. At a finite joint fixed point the products $\ell_A=\chi_A(v_A^2/k^2)$ are finite. A finite $\chi_A$ by itself leaves their scaling undetermined.
For illustration we expand the potentials about $X_B=X_C=Y_C=0$, absorbing a field-independent constant into $\Lambda_k$. A vacuum with $Y_{C,0}\ne0$ instead requires an expansion about that value.
\begin{align}
V_{B,k}(X_B)=\sum_{n=1}^{N_B}\frac{\lambda_{B,n}(k)}{n!}X_B^n,
\end{align}
and
\begin{align}
V_{C,k}(X_C,Y_C)=\sum_{m,n}\frac{\lambda_{C,mn}(k)}{m!n!}X_C^mY_C^n.    
\end{align}
Stationarity at a smooth minimum sets the first derivatives there to zero. The characteristic potential-curvature scales are of order $\lambda_{B,2}b_k^2/Z_{B,k}$ and $\lambda_{C,20}c_k^2/Z_{C,k}$ for a single norm potential. Decoupling of a propagating normal mode requires its physical mass squared to exceed the squared observational momentum. In the ultraviolet, however, these masses are themselves running quantities.  The FRG treatment therefore provides a way of asking whether the broken phase is an infrared phenomenon, a fixed-point property, or a crossover from one to the other.

\subsection{Gauge fixing and tensor decomposition}

A complete Hessian calculation requires gauge fixing for the metric and, when the full two-form action has the shift symmetry, for the KR gauge transformation
$C_{\mu\nu}\rightarrow C_{\mu\nu}+2\nabla_{[\mu}\Lambda_{\nu]}$.
The free massless two-form has a reducible gauge symmetry because $\Lambda_\mu\rightarrow\Lambda_\mu+\nabla_\mu\sigma$ leaves $C_{\mu\nu}$ unchanged. Quantization of this reducible symmetry requires ghosts-for-ghosts~\cite{Bastianelli2005}.  A potential $V_C(C^2-c^2)$ breaks the gauge symmetry in the same sense that a Proca mass breaks the Maxwell gauge symmetry, and the displayed nonminimal curvature couplings also break the shift. The interacting action as written requires a constraint analysis or an explicitly gauge-restored formulation. This is one reason why a full numerical FRG study of Eq. \eqref{truncation} is technically demanding. For a background projection, one can decompose fluctuations as
\begin{align}
  g_{\mu\nu}=\bar g_{\mu\nu}+h_{\mu\nu},\qquad
  B_\mu=\bar B_\mu+\beta_\mu,
  \qquad
  C_{\mu\nu}=\bar C_{\mu\nu}+\gamma_{\mu\nu}.
\end{align}
The tensor fluctuations split into components parallel and transverse to the vacuum manifold. Infinitesimal broken Lorentz transformations are tangent to the vacuum orbit. Normal fluctuations change the constrained invariants.  In some bumblebee models the Nambu-Goldstone modes behave like photons in an axial gauge~\cite{BluhmKostelecky2005}. The potential and the vector constraints determine the normal modes~\cite{BluhmFungKostelecky2008,BluhmGagne2008}. In the KR sector the unbroken subgroup depends on the vacuum two-form~\cite{Altschul2010}. Equation~\eqref{truncation} permits mixed $h\beta$ and $h\gamma$ blocks. Its direct $\beta\gamma$ derivative vanishes at fixed metric. Integrating metric fluctuations or including a mixed operator can couple the two sectors. Section~\ref{S4} evaluates the gauge-invariant reference trace and a massive matter projection. We parameterize the remaining coefficients of the mixed metric-tensor flow. The running action includes the scalar vector-curvature operator $B^2R$ generated in Eq.~\eqref{resolved_sources}. The classical branches derived from Eq.~\eqref{bumblebee_action} correspond to matching $\xi_{B0}=0$. Covariance also permits further kinetic operators and mixed tensor invariants.

\section{Projected beta functions and fixed points}\label{S4}

\subsection{General structure}

The dimensionless coupling vector is chosen as
\begin{align}
  \mathbf{g}=\left(g,\lambda,\chi_B,\rev{\chi_{B0},}\chi_1,\chi_2,\chi_3,\tilde b^2,\tilde c^2,\tilde\lambda_{B,2},\tilde\lambda_{C,20},\ldots\right),
\end{align}
where $\tilde b^2=\frac{b_k^2}{k^2}$ and  $\tilde c^2=\frac{c_k^2}{k^2}$. 
The gravitational beta functions may be written as
\begin{align}
 \beta_g=(2+\eta_N)g, \label{eq:beta_g}
\end{align}
and
\begin{align}
 \beta_\lambda&=(\eta_N-2)\lambda+\mathcal{P}_\lambda(\mathbf{x},\boldsymbol\chi).
 \label{eq:beta_lam}
\end{align}
Here $\eta_N=\partial_t\ln G_k=-\partial_t\ln Z_{N,k}$ with $Z_{N,k}\propto G_k^{-1}$, and $\mathcal P_\lambda=k^{-2}(\partial_t\Lambda_k-\eta_N\Lambda_k)$. We write $\mathbf{x}$ for the remaining variables, including $g,\lambda$ and the tensor-potential coordinates. At any fixed point with $g_*\ne0$, Eq.~\eqref{eq:beta_g} requires $\eta_N^*=-2$. For small curvature couplings,
\begin{align}
 \eta_N(\mathbf{x},\boldsymbol\chi)=\eta_N^{(0)}(\mathbf{x})
 +g\sum_A\alpha_A(\mathbf{x})\chi_A+\cO(\|\boldsymbol\chi\|^2).
 \label{eq:eta_exp}
\end{align}
The reference value $\eta_N^{(0)}$ includes the tensor kinetic and potential sectors at $\chi_A=0$. Minimally coupled fields still contribute to the gravitational traces. The coefficients $\alpha_A$ depend on the regulator, gauge choice and treatment of the tensor modes. To keep the normalization explicit, let $u_A=\bar\xi_{A,k}/(16\pi G_k)$ be the dimensionless coefficient of the curvature vertex with the fields as in Eq.~\eqref{truncation}. Then $\chi_A=16\pi g u_A$ gives the exact identity $\beta_{\chi_A}=(2+\eta_N)\chi_A+16\pi g\,\beta_{u_A}$. A local projection at $g\ne0$ can thus be written as
\begin{align}
 \beta_{\chi_A}=(2+\eta_N)\chi_A+gS_A(\mathbf{x})
 +g\sum_D M_{AD}(\mathbf{x})\chi_D+\cO(\|\boldsymbol\chi\|^2).
 \label{beta_chi_general}
\end{align}
The explicit $+2$ follows from differentiating $k^2\bar\xi_{A,k}$. The functions $S_A,M_{AD}$ parameterize the constant and linear parts of $16\pi\beta_{u_A}$ at fixed $\mathbf{x}$. Neither their magnitudes nor their signs follow from canonical scaling. Even about a zero tensor vacuum, the covariant operators containing two fluctuating tensor fields are allowed. The LV background coefficients require a tensor expectation value. In the same unrescaled field coordinates, the order-parameter equations read
\begin{align}
 \partial_t\tilde b^2&=-2\tilde b^2+\mathcal F_B,\qquad
 \mathcal F_B=k^{-2}\partial_t b_k^2, \label{eq:bbeta}\\
 \partial_t\tilde c^2&=-2\tilde c^2+\mathcal F_C,\qquad
 \mathcal F_C=k^{-2}\partial_t c_k^2. \label{eq:cbeta}
\end{align}
The functions $\mathcal F_B,\mathcal F_C$ require the running potential minima. Equivalently, for canonical fields $s_R=Z_{s,k}^{1/2}s$, $s=B,C$, the dimensionless squared amplitude is $Z_{s,k}v_k^2/k^2$ and its explicit scaling term is $(-2-\eta_s)Z_{s,k}v_k^2/k^2$, where $\eta_s=-\partial_t\ln Z_{s,k}$. The corresponding curvature coupling is $\chi_A/Z_{s,k}$, so the product $\ell_A$ is invariant under this field rescaling. Both a finite dimensionless vacuum amplitude and an order parameter generated only in the infrared are possible.

\emph{One-loop gravitational projection.}
Consider first the gauge-invariant reference theory, with vanishing tensor backgrounds, vanishing potentials and vanishing nonminimal vertices. We use a four-dimensional Euclidean background without boundary. For the Hodge Laplacian $\Delta_p=-\bar\nabla^2+\mathcal E_p$ on $p$-forms, the unweighted local heat coefficients for $p=0,1,2$ are $a_0=(1,4,6)$ and $a_R=(1/6,-1/3,-1)$, where $a_R$ multiplies $R$. They follow from $a_0=d_p=\binom4p$ and $a_R R=d_p R/6-\mathrm{tr}\,\mathcal E_p$. The optimized type-II cutoff $R_k(z)=(k^2-z)\Theta(k^2-z)$ gives $W=\partial_tR_k/(z+R_k)=2\Theta(k^2-z)$ with fixed wave normalization. Write $T_p=\mathrm{Tr}\,W(\Delta_p)$. Including the scalar ghost of Maxwell theory and the reducible two-form ghost system gives \cite{Bastianelli2005}
\begin{equation*}
 \partial_t\Gamma_{\rm mat}
 =\big(\tfrac12 T_1-T_0\big)
 +\big(\tfrac12 T_2-T_1+\tfrac32 T_0\big)
 =\tfrac12(T_2-T_1+T_0). \tag{36a}\label{gauge_trace}
\end{equation*}
For the gauge $p$-form the one-loop determinant has weights $(-1)^{p-l}(p-l+1)/2$ on $\mathrm{Tr}_l\ln(\Delta_l+R_k)$, $0\le l\le p$. Differentiating each logarithm gives Eq.~\eqref{gauge_trace}. For $n>0$ the Mellin moment is
\[
 Q_n[W]=\frac{1}{\Gamma(n)}\int_0^{k^2}2z^{n-1}\dd z
 =\frac{2k^{2n}}{\Gamma(n+1)} .
\]
The local trace is $(4\pi)^{-2}\int\sqrt g\,[a_0 Q_2+a_R R Q_1+\cdots]$. The separate coefficient pairs $(a_0,a_R)$, including determinant weights, are $(1,-1/3)$ for the vector and $(1/2,1/12)$ for the two-form. For example, the two-form curvature coefficient is $(-1)/2-(-1/3)+(3/2)(1/6)=1/12$.

The weighted coefficients are $3/2$ and $-1/4$. Through first order in curvature, the two-form contributes the same coefficients as one real massless scalar. Finite harmonic-mode contributions are omitted from these local volume and curvature coefficients. Using $Q_2[W]=k^4$ and $Q_1[W]=2k^2$ in Eq.~\eqref{truncation}, we obtain the flow density per unit invariant volume and its gravitational projections,
\begin{equation*}
 \partial_t\mathcal L_{\rm mat}
 =\frac{3k^4-k^2 R}{2(4\pi)^2}+\cO(R^2),\qquad
 \Delta\beta_g=-\frac{g^2}{2\pi},\quad
 \Delta\beta_\lambda=\frac{3g}{4\pi}-\frac{g\lambda}{2\pi}.
 \tag{36b}\label{gauge_matching}
\end{equation*}
Matching the volume and scalar-curvature terms in the running action gives
\[
 \left.\partial_t(\Lambda/G)\right|_{\rm mat}=\frac{3k^4}{4\pi},\qquad
 \left.\partial_t(1/G)\right|_{\rm mat}=\frac{k^2}{2\pi}.
\]
Differentiating $g=k^2G$ and $\lambda=\Lambda/k^2$ then produces the two dimensionless contributions displayed there. In harmonic gauge with unit gauge parameters the metric Hessian on a round four-sphere has curvature shifts $2R/3$ on the nine traceless components and zero on the trace, apart from the common $-2\Lambda$. The diffeomorphism ghost has shift $-R/4$ on its four vector components \cite{CodelloPercacciRahmede2008,Dona2014}. The curvature coefficients are consequently $10/6-9(2/3)=-13/3$ for the metric and $4/6-4(-1/4)=5/3$ for the ghost. Set $s=1-2\lambda$. The type-II metric threshold is weighted by $1/s$, while the ghost has no cosmological mass shift. The half-weighted metric trace minus the complex ghost trace gives
\[
 (4\pi)^2\partial_t\mathcal L_{\rm grav+gh}
 =k^4(5/s-4)-k^2R\left(\frac{13}{3s}+\frac{10}{3}\right)+\cO(R^2).
\]

Adding the one-loop metric and diffeomorphism-ghost traces of Ref.~\cite{Dona2014}, Eqs.~(21) and (22), in its type-II harmonic gauge with unit gauge parameters gives a closed background Einstein-Hilbert reference flow. We omit anomalous-dimension insertions in the cutoff derivative, retaining the cosmological constant in the propagator. The sum reads
\begin{equation*}
 \begin{aligned}
 \beta_g&=2g-C(\lambda)g^2,& C(\lambda)&=\frac{23+26/s}{6\pi},\\
 \beta_\lambda&=-2\lambda+gU(\lambda)-g\lambda C(\lambda),&
 U(\lambda)&=\frac{10/s-5}{4\pi}.
 \end{aligned} \tag{36c}\label{eq:ref_flow}
\end{equation*}
The non-Gaussian zero obeys $g_*=2/C(\lambda_*)$ and $184\lambda_*^2-166\lambda_*+15=0$. On the side $s>0$ connected to small $\lambda$, its coordinates and the eigenvalues of $-\partial\beta_i/\partial g_j$ are
\begin{equation*}
 \lambda_*=\frac{83-\sqrt{4129}}{184}\simeq0.101863,\quad
 g_*\simeq0.677408,\quad
 \theta_{1,2}\simeq2.29992\pm0.71448\,i .
 \tag{36d}\label{ref_fixed}
\end{equation*}
For the linearization, $C'=52/(6\pi s^2)$ and $U'=20/(4\pi s^2)$, where primes mean $\partial_\lambda$. At fixed $g,\lambda$ independent differentiation gives the matrix
\[
 B_*=
 \left.\begin{pmatrix}
 2-2gC & -g^2C'\\
 U-\lambda C & -2+g(U'-C-\lambda C')
 \end{pmatrix}\right|_*
 \simeq\begin{pmatrix}-2&-1.996532\\0.300742&-2.599848\end{pmatrix}.
\]
Its trace and determinant are $-4.599848$ and $5.800138$ to the stated precision. Solving $\theta^2+\mathrm{tr}(B_*)\theta+\det(B_*)=0$ gives Eq.~\eqref{ref_fixed}. Appendix~\ref{projectors} also evaluates the gauge-matter trace one curvature order higher. Equation~\eqref{gauge_curvature_squared} separates the Weyl, Euler and $R^2$ contributions that an Einstein-Hilbert projection discards.
The second root lies across the pole and has negative $g_*$. As a check on the threshold dependence, dropping terms of order $g^2\lambda$ from $\beta_g$ and $g\lambda^2$ from $\beta_\lambda$ gives $\beta_g=2g-49g^2/(6\pi)$ and $\beta_\lambda=-2\lambda+5g/(4\pi)-19g\lambda/(6\pi)$. This approximation gives $g_*=12\pi/49$, $\lambda_*=15/136$ and $\theta=(2,136/49)$. Both calculations give two UV-attractive directions within this two-coordinate projection. Whether the full tensor system shares them requires its own stability matrix.

\emph{Matter contribution to a curvature vertex.}
A separate projection probes the interactions of Eq.~\eqref{truncation}. Expand about zero tensor field with a positive mass parameter in each sector. Write $A_1=Z_{B,k}^{1/2}B$ and $A_2=Z_{C,k}^{1/2}C$, $\rho_p=(A_p,A_p)=A_{\mu_1\ldots\mu_p}A^{\mu_1\ldots\mu_p}/p!$, and $V_p=m_p^2\rho_p/2+h_p\rho_p^2/4+\cO(\rho_p^3)$. The first insertion below uses a norm-only potential. Equation~\eqref{quartic_invariants} subsequently allows both parity-even quartics. On a round background the curvature term is $\alpha_p R\rho_p/2$. With $\kappa_k=8\pi G_k$ the normalization in Eq.~\eqref{truncation} gives
\begin{equation*}
 \alpha_1=-\frac{\bar\xi_{B0,k}+\bar\xi_{B,k}/4}{\kappa_k Z_{B,k}},\qquad
 \alpha_2=-\frac{2}{\kappa_k Z_{C,k}}
 \left(\frac{\bar\xi_{1,k}}4+\frac{\bar\xi_{2,k}}6+\bar\xi_{3,k}\right).
 \tag{36e}\label{round_vertices}
\end{equation*}
Thus a round background resolves one combination per sector.

At zero probe the Hessian is $\delta d+m_p^2+\alpha_pR$, where $\delta$ is the adjoint of $d$. We regulate its propagating coexact modes with $R_k(\Delta_p)$, hold the algebraic longitudinal normalization fixed and take $m_p^2+\alpha_pR>0$. The exact modes then have no cutoff derivative. Up to harmonic modes, the coexact trace is $T_p^\perp=\sum_{j=0}^p(-1)^{p-j}T_j$ for any common spectral weight \cite{Buchbinder2008,Elizalde1996}. Both massive sectors have $(a_0^\perp,a_R^\perp)=(3,-1/2)$. Defining $D_p=1+m_p^2/k^2$, we find the contribution of each sector at zero probe,
\begin{equation*}
 \partial_t\mathcal L_{p,0}
 =\frac{1}{(4\pi)^2}\left[\frac{3k^4}{2D_p}
 -\frac{k^2R}{2}\left(\frac1{D_p}+\frac{3\alpha_p}{D_p^2}\right)\right]
 +\cO(R^2). \tag{36f}\label{massive_trace}
\end{equation*}
The factor in the cutoff trace is $2\Theta(k^2-z)/(D_p+\alpha_p R/k^2)$. Multiplying $(3k^4-k^2 R)/[2(4\pi)^2]$ by $D_p^{-1}-\alpha_p R/(k^2D_p^2)$ gives Eq.~\eqref{massive_trace}. The corresponding contribution of one massive species to the gravitational beta functions is
\[
 \Delta\beta_g=-\frac{g^2}{2\pi}X_p,\qquad
 \Delta\beta_\lambda=\frac{3g}{4\pi D_p}-\frac{g\lambda}{2\pi}X_p,\qquad
 X_p=D_p^{-1}+3\alpha_pD_p^{-2}.
\]

The quartic Hessian inserts $h_p(\rho_p\mathbf1+2 A_p\otimes A_p)$ in the trace. At coincidence the parity-even kernel on the round sphere is proportional to the identity on the form fiber. Its first insertion therefore gives $h_p(1+2/d_p)\rho_p\,\partial_{m_p^2}(\partial_t\mathcal L_{p,0})$. Matching the coefficients of $\rho_p/2$ and $R\rho_p/2$, at one loop on a fixed metric and with fixed field normalization, yields
\begin{equation*}
 \begin{aligned}
 \left.\partial_t m_p^2\right|_{\rm mat}
 &=-\frac{3h_p k^2(1+2/d_p)}{(4\pi)^2D_p^2},\\
 \left.\partial_t\alpha_p\right|_{\rm mat}
 &=\frac{h_p(1+2/d_p)}{(4\pi)^2}
 \left(\frac1{D_p^2}+\frac{6\alpha_p}{D_p^3}\right).
 \end{aligned} \tag{36g}\label{curvature_source}
\end{equation*}
In particular, a nonzero quartic generates a curvature vertex even at $\alpha_p=0$. The factors $1+2/d_p$ are $3/2$ for the vector and $4/3$ for the two-form. The source decouples as $k^4/m_p^4$ at large $m_p/k$. The positive-mass projection retains three propagating modes per sector as $m_p$ decreases. The massless gauge theory in Eq.~\eqref{gauge_trace} has a different constraint structure. Equation~\eqref{curvature_source} supplies a matter contribution in a symmetric expansion. The full flow also involves mixed metric-tensor traces and fluctuations about the chosen vacuum.

The individual source terms can also be extracted at vanishing curvature vertices. Use canonical Euclidean coefficients defined by
$+\zeta_B A^\mu A^\nu R_{\mu\nu}+\zeta_{B0}\rho_1 R$ for the vector and $+\sum_i\zeta_i\mathcal I_i[A_2]$ for the two-form. Thus $\zeta_A=-\bar\xi_{A,k}/(2\kappa_k Z_{p,k})$ for the corresponding operator. With $q_p=h_p/[(4\pi)^2D_p^2]$, the product-space projections of Appendix~\ref{projectors} give
\begin{equation*}
 \begin{aligned}
 \left.(\partial_t\zeta_B,\partial_t\zeta_{B0})\right|_{\rm mat,\,\zeta=0}
 &=q_1(5/3,1/3),\\
 \left.(\partial_t\zeta_1,\partial_t\zeta_2,\partial_t\zeta_3)\right|_{\rm mat,\,\zeta=0}
 &=q_2(2/3,-1/2,1/4).
 \end{aligned}
 \tag{36h}\label{resolved_sources}
\end{equation*}
The nonzero $\partial_t\zeta_{B0}$ generates $B^2R$ even if its coefficient is set to zero at a matching scale. In the unrescaled field coordinates of Eq.~\eqref{beta_chi_general}, the corresponding source is $S_A^{\rm mat}=-16\pi Z_{p,k}(\partial_t\zeta_A)_{\zeta=0}$. Contracting Eq.~\eqref{resolved_sources} on a round background recovers both sources in Eq.~\eqref{curvature_source}.

\emph{Quartic interactions from two insertions.}
To determine whether the norm-only potential is preserved by the flow, take a constant tensor probe on flat Euclidean space. In four dimensions a parity-even two-form admits two independent quartics \cite{Altschul2010}. For the canonically normalized form let $\upsilon=(A_2,\star A_2)$ with $\star^2=1$. Thus $\upsilon=Z_{C,k}Y_{C,\mathrm E}/2$ in the Euclidean continuation of the manuscript's conventions. We use a fixed configuration-space measure and the coexact cutoff above. At the scale of projection set the independent sixth- and higher-order potential vertices to zero and take
\begin{equation*}
 V_1=\tfrac12m_1^2\rho_1+\tfrac14 h_1\rho_1^2,\qquad
 V_2=\tfrac12m_2^2\rho_2+\tfrac14h\rho_2^2+\tfrac14j\upsilon^2 .
 \tag{36i}\label{quartic_invariants}
\end{equation*}
Here $h=h_2$ and $j$ is dimensionless. In the original potentials, at zero Euclidean probe with $Y_{C,\mathrm E}=0$, these parameters are
\[
 (m_1^2,h_1)=\left(\frac{2V'_B}{Z_B},\frac{2V''_B}{Z_B^2}\right),\qquad
 (m_2^2,h,j)=\left(\frac{4V_{C,X}}{Z_C},\frac{8V_{C,XX}}{Z_C^2},
                       \frac{8V_{C,YY}}{Z_C^2}\right).
\]
With zero tensor background the quartic tadpole is independent of external momentum, consistent with the fixed wave normalization of this matter calculation. All potential derivatives are evaluated at the shifted arguments of Eq.~\eqref{truncation} for vanishing fields. For orthonormal form components the interaction Hessian $U$ is obtained by differentiating the quartic part twice. Writing $A=A_p$, $\rho=\rho_p$, and $aa^{\sf T}$ for the rank-one operator $a\otimes a$, this gives
\begin{equation*}
 \begin{aligned}
 U_1&=h_1(\rho\mathbf1+2AA^{\sf T}),\\
 U_2&=h(\rho\mathbf1+2AA^{\sf T})
       +j[\upsilon\star+2(\star A)(\star A)^{\sf T}].
 \end{aligned}\tag{36j}\label{quartic_hessians}
\end{equation*}

Let $n$ be the unit loop momentum and let $Q=n\wedge\iota_n$, $P=\mathbf1-Q$ be its exact and coexact projectors. The wedge uses the metric-dual one-form to $n$. Write $w=m_p^2/k^2>0$, $\vartheta=(1+w)^{-1}$, and $\mathcal N=(4\pi)^2$. For momenta inside the cutoff ball the zero-probe regularized propagator and cutoff derivative are
\begin{equation*}
 G_0=k^{-2}(\vartheta P+w^{-1}Q),\qquad \partial_t R_k=2k^2P .
 \tag{36k}\label{G_0}
\end{equation*}
In the Wetterich trace the expansion is $G_0-G_0UG_0+G_0UG_0UG_0+\cdots$. The four-ball has volume $\int_{q^2<k^2}\dd^4q/(2\pi)^4=k^4/(2\mathcal N)$. After the radial integral, $\langle\cdot\rangle$ denotes the normalized angular average on $S^3$. Using $w^{-1}=\vartheta(1+w^{-1})$ gives
\begin{equation*}
 \begin{aligned}
 (\partial_t V_p)_{A^2}
  &=-\frac{k^2\vartheta^2}{2\mathcal N}\langle\mathrm{tr}(P U)\rangle,\\
 (\partial_t V_p)_{A^4}
  &=\frac{\vartheta^3}{2\mathcal N}
   \left[\langle\mathrm{tr}(P U^2)\rangle
    +\frac1w\langle\mathrm{tr}(P U Q U)\rangle\right].
 \end{aligned}\tag{36l}\label{double_insertion}
\end{equation*}
These Taylor coefficients are taken at zero probe. For a finite probe the inverse expansion is controlled when $\|U\|\ll m_p^2$ on this branch. The second insertion can propagate through the algebraic $Q$ sector between the vertices. Its contribution is fixed by the inverse mass term in Eq.~\eqref{quartic_hessians}. The positive-mass expansion consequently has a singular $w\to0$ limit. Quantizing the massless gauge branch gives the separate trace in Eq.~\eqref{gauge_trace}.
For the vector, $\langle(n\cdot A)^2\rangle=\rho/4$ and $\langle(n\cdot A)^4\rangle=\rho^2/8$. The two quartic averages in Eq.~\eqref{double_insertion} are $9h_1^2\rho^2$ and $h_1^2\rho^2/2$. For the two-form, an orthogonal frame brings $A$ to $a\,e^{12}+b\,e^{34}$, giving $\rho=a^2+b^2$, $\upsilon=2ab$. Averaging the two plane projections as in Appendix~\ref{projectors}, then matching $\rho^2/4$ and $\upsilon^2/4$, yields the dimensionless quartic flows
\begin{equation*}
 \begin{aligned}
 \mathcal N\,\partial_t h_1&=\vartheta_1^3 h_1^2(18+1/w_1),\\
 \mathcal N\,\partial_t h&=2\vartheta_2^3
  \left[7h^2+2hj+2j^2+\frac{2(h^2+j^2)}{3w_2}\right],\\
 \mathcal N\,\partial_t j&=2\vartheta_2^3
  \left[6hj+5j^2+\frac{h^2+12hj+16j^2}{3w_2}\right].
 \end{aligned}\tag{36m}\label{quartic_flow}
\end{equation*}
The index on $w_p$ or $\vartheta_p$ specifies the mass in the internal propagator. From the first insertion and $\partial_t w_p=k^{-2}\partial_t m_p^2-2w_p$,
\begin{equation*}
 \partial_t w_1=-2w_1-\frac{9h_1\vartheta_1^2}{2\mathcal N},\qquad
 \partial_t w_2=-2w_2-\frac{(4h+j)\vartheta_2^2}{\mathcal N}.
 \tag{36n}\label{mass_flows_extended}
\end{equation*}
Even at $j=0$, the source is $\partial_t j=2h^2/[3\mathcal N w_2(1+w_2)^3]$. Thus an interacting norm-only two-form generates the second parity-even quartic. At $j=0$ its initial rate relative to that of $h$ is $\partial_t j/\partial_t h=(21w_2+2)^{-1}$ for $h\ne0$. For $m_2=k$ it is $1/23$. Equation~\eqref{finite_form_trace} gives an independent finite-amplitude expression for the same tensor trace. For an explicit matching calculation set $j(k_0)=0$, $h(k_0)=h_0$ and $m_2(k_0)=m>0$. At order $h_0^2$ the running of $m$ and $h$ in the source changes the answer only at higher order. With $x=k^2/m^2$ and $x_0=k_0^2/m^2$, integration gives
\[
 j(k)=\frac{h_0^2}{3\mathcal N}\,[F(x)-F(x_0)]+\cO(h_0^3),\qquad
 F(x)=x-3\ln(1+x)+\frac{4x+5x^2}{2(1+x)^2}.
\]
Indeed $F'(x)=x^3/(1+x)^3$. With matching scale $k_0=m$, the infrared value is $j(0)=-h_0^2(17/8-3\ln2)/(3\mathcal N)+\cO(h_0^3)$. The sign follows because the positive beta function is integrated toward decreasing $k$. The approach to this value is proportional to $k^8$ at this order. For finite positive masses the quadratic form $7h^2+2hj+2j^2$ is positive definite. Within this matter projection a simultaneous quartic zero therefore requires $h_1=h=j=0$, at which $\partial_t w_p=-2w_p$. Gravitation, further potential vertices and a broken-vacuum Hessian enter the full fixed-point problem.

\emph{Curvature-vertex mixing.}
To first order in curvature, an existing vertex contributes its Hessian $K_R$ to the inverse propagator. At order $RA^2$ there are two terms. The first is the curvature heat coefficient of the single $U$ insertion, already projected in Eq.~\eqref{resolved_sources} for $j=0$. The second comes from inserting both $U$ and $K_R$ in either order. Since $K_R$ already contains one curvature tensor, the latter contraction only needs the flat angular kernel,
\begin{equation*}
 (\partial_t\mathcal L)_{U K_R}
 =\frac{\vartheta^3}{\mathcal N}
 \left[\langle\mathrm{tr}(P U K_R)\rangle+
 w^{-1}\langle\mathrm{tr}(P U Q K_R)\rangle\right] .
 \tag{36o}\label{curvature_mixed_insertion}
\end{equation*}
Use $S_{\mu\nu}=R_{\mu\nu}-g_{\mu\nu}R/4$ and the Weyl tensor $W_{\mu\nu\rho\sigma}$. The corresponding canonical coefficients for traceless Ricci, Weyl and scalar curvature are obtained by the decomposition in Eq.~\eqref{weyl_decomp},
\begin{equation*}
 \begin{aligned}
 (r_{1S},r_{10})&=(\zeta_B,\ \zeta_{B0}+\zeta_B/4),\\
 (r_{2S},r_{2W},r_{20})&=(\zeta_1+2\zeta_2,\ \zeta_2,\ \zeta_3+\zeta_1/4+\zeta_2/6).
 \end{aligned}\tag{36p}\label{irreducible_vertices}
\end{equation*}
In this basis the linear response is diagonal. The table gives the source $s_i$ and the coefficient $d_i$ in the matter contribution $\mathcal N\,\partial_t r_i=\vartheta_p^2s_i+\vartheta_p^3d_i r_i$,
\begin{equation*}
 \begin{array}{c|cc}
 i & s_i & d_i \\ \hline
 1S &5h_1/3 & h_1[3+2/(3w_1)]\\
 10 &3h_1/4 & 9h_1\\
 2S &(j-h)/3 & (h-j)[2+2/(3w_2)]\\
 2W &-(h+j)/2 & (h+j)(2+1/w_2)\\
 20 &(4h+j)/12&8h+2j
 \end{array}\tag{36q}\label{curvature_mixing}
\end{equation*}
For example, $\alpha_1=2r_{10}$ and $\alpha_2=4r_{20}$. The last row gives $\mathcal N\,\partial_t\alpha_2=(4h+j)(\vartheta_2^2+6\alpha_2\vartheta_2^3)/3$, which recovers Eq.~\eqref{curvature_source} when $j=0$. These five coefficients determine the response to nonzero initial vertices in the specified matter trace. Critical exponents of the coupled gravity-tensor system require the remaining metric fluctuations.

\emph{The Hessian at a smooth symmetry-breaking minimum.}
One part of the broken-phase calculation can be performed before choosing a regulator for its constraints. Take a flat Euclidean background with constant canonical form $A$, $\Lambda=0$, and $V_p=h_p(\rho-v_p^2)^2/4$ at $\rho=v_p^2>0$. Write $a$ for its fluctuation and $\gamma_{\mu\nu}$ for the metric fluctuation, raising its indices with the background. For the two-form take a simple background ($\upsilon=0$), optionally retaining $j\upsilon^2/4$. Define $N_{\mu\nu}^{(p)}=A_{\mu I} A_\nu{}^I/(p-1)!$, where $I$ contains $p-1$ antisymmetric indices. Since both the potential and its first derivative vanish, its full quadratic density is
\begin{equation*}
 \mathcal L_{V,p}^{(2)}=\frac{h_p}{4}
 \left[2(A,a)-N_{\mu\nu}^{(p)}\gamma^{\mu\nu}\right]^2
 +\begin{cases}0,&p=1,\\ j(\star A,a)^2,&p=2.\end{cases}
 \tag{36r}\label{broken_potential_hessian}
\end{equation*}
In particular the potential generates the mixed term $-h_p(A,a)N_{\mu\nu}^{(p)}\gamma^{\mu\nu}$. The metric variation of $\upsilon$ is proportional to $\upsilon$ and vanishes on the chosen two-form background. For the canonical vector and two-form backgrounds denoted by $v,c$ and fluctuations $a_1,a_2$, the curvature part of the mixed Hessian is
\begin{equation*}
 \begin{aligned}
 \mathcal L_\zeta^{(1,1)}
 &=2\zeta_B v^\mu a_1^\nu R^{(1)}_{\mu\nu}
   +2\zeta_{B0}(v,a_1)R^{(1)}
   +2\zeta_1 c^{\mu\alpha}a_2^{\nu}{}_{\alpha}R^{(1)}_{\mu\nu}\\
 &\quad+2\zeta_2 c^{\mu\nu}a_2^{\rho\sigma}R^{(1)}_{\mu\nu\rho\sigma}
   +2\zeta_3 c_{\mu\nu}a_2^{\mu\nu}R^{(1)} .
 \end{aligned}\tag{36s}\label{broken_mixed_hessian}
\end{equation*}
Here the curvatures are first order in $\gamma$. Each term follows by replacing either form in its quadratic vertex by a fluctuation. The background field strengths vanish, so the kinetic terms give no mixed term on this background.
For a single vector with vanishing nonminimal vertices, the mixed potential term can be retained exactly in the one-loop determinant for a generic Fourier direction. Put $v_\parallel=v\cdot n\ne0$, $a_\parallel=n\cdot a_1$, $K_T=q^2+R_k(q^2)$, and let $H_{g,k}$ denote the gauge-fixed pure metric Hessian including its regulator. Shift $a_\parallel$ by $[(Pv,Pa_1)-N^{(1)}_{\mu\nu}\gamma^{\mu\nu}/2]/v_\parallel$. The transformation has unit Jacobian and completes the square in Eq.~\eqref{broken_potential_hessian}. The resulting bosonic determinant for this mode is
\begin{equation*}
 \det H_{g,1;k}=(\det H_{g,k})\,K_T^3\,(2h_1 v_\parallel^2).
 \tag{36t}\label{broken_vector_det}
\end{equation*}
At fixed background and couplings the last factor has zero cutoff derivative. The vector contribution to the regulator trace for this mode is $3\partial_tR_k/(2K_T)$. Directions with $v_\parallel=0$ have an auxiliary zero mode and require separate treatment. For a two-form the exact momentum subspace has dimension three. The potential Hessian there has rank at most one for a norm-only minimum and at most two with the $j$ term. Accordingly, a full trace at a broken minimum requires the constraints and the nonminimal mixed vertices in Eq.~\eqref{broken_mixed_hessian}. The positive-mass thresholds above cannot be evaluated at $w=0$ to obtain that trace.

\subsection{Existence of a deformed Reuter fixed point}

Let $(\mathbf{x}_0,\boldsymbol 0)$ solve the reference equations $\boldsymbol\beta_x(\mathbf{x}_0,0)=0$, and write $g_0,\lambda_0$ for its gravitational coordinates. Such a reference point must be found in the system with the chosen tensor content. Define the source $\mathbf{s}=g_0\mathbf S(\mathbf x_0)$ and evaluate the following derivative blocks at this point, giving
\begin{align}
 \binom{\boldsymbol\beta_x}{\boldsymbol\beta_\chi}
 =\binom{0}{\mathbf s}
 +\begin{pmatrix} A & P\\ Q & D\end{pmatrix}
  \binom{\delta\mathbf{x}}{\boldsymbol\chi}
 +\cO\big(\|(\delta\mathbf{x},\boldsymbol\chi)\|^2\big).
 \label{linear_system}
\end{align}
In particular, $D_{AD}=(2+\eta_N^{(0)})\delta_{AD}+g_0 M_{AD}$. For $g_0\ne0$ the first term vanishes at the reference point. If $A$ is invertible, elimination of $\delta\mathbf{x}$ gives
\begin{align}
 \mathcal D=D-QA^{-1}P,\qquad
 \boldsymbol\chi^*=-\mathcal D^{-1}\mathbf{s}+\cO(\|\mathbf{s}\|^2),
 \qquad
 \delta\mathbf{x}^*=-A^{-1}P\boldsymbol\chi^*+\cO(\|\mathbf{s}\|^2).
 \label{chi_star}
\end{align}
This local expansion requires an invertible $\mathcal D$ and a small displacement within the domain of the Taylor expansion. More precisely, a smooth family of beta functions through a source-free zero with nonsingular full Jacobian has a nearby zero for a sufficiently small deformation. Freezing $\mathbf{x}$ gives the simpler block result $-D^{-1}\mathbf{s}$ when feedback is neglected. There are three physically distinct cases.
The first one is vanishing curvature couplings, where at $\mathbf{s}=0$, $\boldsymbol\chi^*=0$ is a solution. With an autonomous curvature block, positive real parts of the eigenvalues of $D$ give irrelevant curvature directions. With mixing, the full stability matrix determines relevance. The next case is interacting Lorentz sector. A small nonzero source can shift $\boldsymbol\chi^*$ to a finite value. Observable Lorentz breaking additionally requires a nonzero tensor vacuum along the trajectory. The last case is
deegenerate linear system, where a singular Jacobian leaves the local existence test inconclusive. In the reduced linear system a source outside the range of $\mathcal D$ is incompatible, while a source in its range leaves null directions undetermined. Higher orders or additional operators may resolve them.

The next step is to examine critical exponents. Linearizing around the fixed point gives
\begin{align}
  \partial_t \delta g_i=B_{ij}\delta g_j,
  \qquad
  B_{ij}=\left.\frac{\partial\beta_i}{\partial g_j}\right|_{\mathbf{g}=\mathbf{g}_*}.
\end{align}
The critical exponents are minus the eigenvalues of $B_{ij}$, which is
$\theta_I=-\mathrm{eig}(B)$. Positive $\operatorname{Re}\theta_I$ correspond to ultraviolet-attractive directions, hence relevant parameters that must be fixed by measurement.  Negative $\operatorname{Re}\theta_I$ correspond to irrelevant directions whose amplitudes are fixed on the ultraviolet critical surface. A vanishing real part requires further analysis. For the curvature block at a nearby fixed point the linearization gives
\begin{align}
 B^{(\chi)}_{AD}=(2+\eta_N^*)\delta_{AD}+g_*M_{AD}(\mathbf{x}_*)+
 \cO(\|\boldsymbol\chi^*\|).
\end{align}
If the system is block triangular, the curvature exponents are
\begin{align}
 \theta_I^{(\chi)}=-\operatorname{eig}_I(B^{(\chi)}).
\end{align}
In a coupled system one must diagonalize the full matrix $B$. The $+2$ in $\partial_t(k^2\bar\xi)$ gives $\theta=-2$ if all dimensionful $\bar\xi$ are held fixed and quantum running is switched off. At an interacting gravity fixed point the normalization by $G_k$ and vertex renormalization both matter. The physical low-energy combinations $\ell_A=\chi_A(v_A^2/k^2)$ also depend on the running vacuum amplitudes. To make the preceding discussion concrete, consider the reduced system
\begin{align}
 \beta_g&=2g-ag^2, \label{eq:toy_g}\\
 \beta_\lambda&=-2\lambda+bg-cg\lambda, \label{eq:toy_lam}\\
 \beta_{\chi_B}&=2\chi_B+g(s_B+m_B\chi_B+n\chi_C), \label{toy_b}\\
 \beta_{\chi_C}&=2\chi_C+g(s_C+m_C\chi_C+n\chi_B). \label{toy_c}
\end{align}
Here $\chi_C$ denotes one two-form curvature coordinate, and $a,b,c,s_A,m_A,n$ are illustrative constants. Since $\eta_N=-ag$ in this example, $m_B,m_C$ include the normalization contribution $-a$. The gravitational fixed point is
\begin{align}
 g_*=\frac{2}{a},\qquad \lambda_*=\frac{b}{a+c},
\end{align}
for $a>0$ and $a+c\ne0$. With $d_B=2+g_*m_B$, $d_C=2+g_*m_C$, $h=g_*n$ and $\Delta=d_Bd_C-h^2\ne0$, the curvature fixed point is
\begin{align}
 \begin{pmatrix}\chi_B^*\\ \chi_C^*\end{pmatrix}
 =-\frac{g_*}{\Delta}\begin{pmatrix}d_Cs_B-hs_C\\d_Bs_C-hs_B\end{pmatrix}.
 \label{toy_fixed}
\end{align}
Mixing of the beta functions can shift both couplings even if only one source is present. At $\Delta=0$ the linear system has no solution or a family, according to the source. In this example the stability matrix is block triangular. The gravitational exponents are $\theta_g=2$ and $\theta_\lambda=2+2c/a$. The curvature exponents are

\begin{align}
  \rev{\theta_{\pm}=-2-}\frac{g_*}{2}\left[m_B+m_C\pm\sqrt{(m_B-m_C)^2+4n^2}\right].
\end{align}
This formula is useful for interpretation even though the coefficients are not universal.  \rev{If $\mu_I$ is an eigenvalue of the matrix with diagonal entries $m_B,m_C$ and off-diagonal entries $n$, then $\theta_I=-2-g_*\mu_I$. For $g_*>0$ the direction is relevant only if $\mu_I<-2/g_*$.}  In this sense asymptotic safety does not automatically suppress Lorentz violation; it classifies which LV combinations are free data and which are predictions.

Perturbative calculations provide complementary information about the vector sector. The scale-free quadratic-gravity model has been studied at one loop for renormalization and dynamical symmetry breaking~\cite{Lehum2024}. Metric-affine calculations give radiative corrections to the bumblebee and its matter couplings, an effective action in a broken vacuum, and quantum corrections with a Maxwell field~\cite{Delhom:2020gfv,Delhom:2022xfo,Lehum:2024ovo}. These works motivate treating tensor couplings and vacuum amplitudes as running quantities in the metric-tensor theory space.

\section{RG-improved static spherical geometries}\label{S5}

\subsection{Scale setting}

Asymptotic-safety effects in black holes are often discussed through RG improvement~\cite{BonannoReuter2000,KochSaueressig2014}.  One first writes a classical metric, then replaces couplings by running quantities evaluated at a scale $k(r)$.  This procedure is not a substitute for solving the full quantum equations of motion, but \rev{it provides a phenomenological prescription} when the running is slow or when one wants to identify qualitative ultraviolet trends.

For a static spherical geometry the scale is usually chosen as
\begin{align}
  k(r)=\frac{\zeta}{d(r)},
\end{align}
where $d(r)$ is a proper radial distance and $\zeta$ is an order-one constant.  \rev{For an asymptotically flat reference metric $d(r)/r\to1$. A constant asymptotic radial rescaling changes the proportionality factor, which may be absorbed into $\zeta$.}  Near a classical singularity the distance depends on the reference geometry. Iterative improvement can also make the scale depend on the improved metric~\cite{Platania2019}. For the leading-power estimate below we choose
\begin{align}
  k(r)=\frac{\zeta}{r}.
\end{align}
This is sufficient to display the leading fixed-point behavior:
\begin{align}
  G_k=\frac{g(k)}{k^2}\rightarrow \frac{g_*}{k^2},
  \qquad
  \Lambda_k=\lambda(k)k^2\rightarrow \lambda_*k^2.
\end{align}
With $k=\zeta/r$, one has $G(r)\sim g_*r^2/\zeta^2$ and $\Lambda(r)\sim\lambda_*\zeta^2/r^2$ in the ultraviolet region.

The LV combinations are improved similarly, e.g., $\ell_A(r)=\ell_A(k(r))$. \rev{To linear order near a diagonalizable fixed point, we have}
\begin{align}
  \rev{\ell_A(k)\simeq}\ell_A^*+\sum_I C_I V_A^{(I)}\left(\frac{k}{k_0}\right)^{-\theta_I},
  \label{ell_running}
\end{align}
\rev{where $V_A^{(I)}=\nabla_{\mathbf g}\ell_A|_*\cdot v^{(I)}$ projects a stability eigenvector onto the product $\ell_A$. If both factors of the product vanish at the fixed point, the linear correction vanishes and the first contribution can be quadratic.}  \rev{For a diagonalizable flow the real part controls decay. If $\operatorname{Re}\theta_I>0$}, deviations from the fixed point vanish as $k\to\infty$.  \rev{If $\operatorname{Re}\theta_I<0$}, the corresponding deviation grows toward the ultraviolet and must be set to zero for an ultraviolet-complete trajectory.

\subsection{Bumblebee Schwarzschild-like solution}

The classical infrared metric of the radial bumblebee solution is Eq. \eqref{casana_solution}. For phenomenology we choose the following RG-improved ansatz, with phenomenological cosmological term $\Lambda(r)$. For $\Lambda\ne0$ an exact classical extension requires solving the tensor equation and specifying the potential \cite{MalufNeves2021}. The line element is
\begin{align}
  \dd s^2=-f_B(r)\dd t^2+\frac{1+\ell_B(r)}{f_B(r)}\dd r^2+r^2\dd\Omega^2,
\end{align}
with
\begin{align}
  f_B(r)=1-\frac{2M G(r)}{r}-\frac{\Lambda(r)r^2}{3}.
\end{align}
\rev{Keeping only the fixed-point values with $k=\zeta/r$,}
\begin{align}
  f_B(r)\simeq1-\frac{2Mg_*}{\zeta^2}r-\frac{\lambda_*\zeta^2}{3}.
\end{align}
The $1/r$ singularity of the Schwarzschild potential is softened because $G(r)\propto r^2$. The cosmological term shifts the constant in $f_B$ and the mass term gives a nonzero first derivative. Both enter the central regularity test below. Subleading flow corrections can change this expansion. Nevertheless, the leading mass term becomes less singular.  This is the same qualitative mechanism familiar from RG-improved Schwarzschild geometries in asymptotic safety. The radial LV factor changes the proper distance and therefore the scale setting.  A commonly used radial prescription integrates the modulus of the radial line element along a specified constant-$t$ path \cite{BonannoReuter2000}, giving
\begin{align}
  d(r)=\int_0^r \dd r'\rev{\sqrt{\left|\frac{1+\ell_B(r')}{f_B(r')}\right|}}.
\end{align}
\rev{It measures spatial length in a static patch and the magnitude of a timelike interval where $f_B<0$. On a fixed integration interval where the variation is uniform and no zero of $f_0$ is crossed, write $f_B=f_0+\delta f$. To first order,}
\begin{align}
  k(r)=k_0(r)\left[1-\frac12\rev{\left\langle\ell_B-\delta f/f_0\right\rangle_r+\cO(\delta^2)}\right],
\end{align}
where $k_0(r)$ is the scale choice at $\ell_B=0$ and \rev{$\langle X\rangle_r=\int_0^r X\,\dd r/\sqrt{|f_0|}\big/\int_0^r\dd r/\sqrt{|f_0|}$ is the reference-path average. Holding $f_0$ fixed gives the $\ell_B$-only term. A self-consistent choice also varies $G(k)$ and $\Lambda(k)$ through $k$.}  This correction is usually negligible in weak fields, but it can matter near the crossover between classical and fixed-point regimes.

The generated scalar vertex provides a check on infrared matching. Retain $+\xi_{B0}B^2R/(2\kappa)$ in the classical action at a smooth radial vacuum with $\Lambda=0$. The fixed-amplitude metric variations on the Schwarzschild-like candidate amount to replacing $\xi_B$ by $\xi_B/P_r$, where $P_r=1+\xi_{B0}b^2\ne0$. Thus $g_{rr}=\sigma/(1-2\mu/r)$ with $\sigma=1+\xi_B b^2/P_r$. Independent variation of the radial vector gives $\xi_B R^r{}_r+\xi_{B0}R=0$. Since $R^r{}_r=0$ and $R=2(\sigma-1)/(\sigma r^2)$, the candidate requires $\xi_B\xi_{B0}=0$. The deformed branch in Eq.~\eqref{casana_solution} therefore requires the original matching condition $\xi_{B0}=0$.

Let us analyze horizon and temperature shifts. Let $r_h$ be the simple black-hole horizon adjacent to the static exterior, with $f_B(r_h)=0$ and $0<1+\ell_B(r_h)<\infty$. With a positive cosmological term the largest root can instead be a cosmological horizon. Fix the normalization of the static Killing time in comparing solutions. Since $\ell_B$ appears only in $g_{rr}$ for the simple branch, the coordinate position of the horizon is governed by $G(r)$ and $\Lambda(r)$, not directly by $\ell_B$.  The surface gravity, however, depends on the normalization of the radial metric:
\begin{align}
  \kappa_h=\frac12\frac{f_B'(r_h)}{\sqrt{1+\ell_B(r_h)}}.
\end{align}
The Hawking temperature follows from $T_H=|\kappa_h|/(2\pi)$~\cite{Hawking1975}, giving
\begin{align}
  T_H=\frac{\rev{\lvert f_B'(r_h)\rvert}}{4\pi\sqrt{1+\ell_B(r_h)}}.
  \label{temperature_bumblebee}
\end{align}
For a perturbation of a simple reference horizon $f_0(r_0)=0$, with $\ell_0=0$,
\begin{align}
 \delta r_h=-\frac{\delta f(r_0)}{f_0'(r_0)},\qquad
 \frac{\delta T_H}{T_0}=-\frac{\ell_B(r_0)}2+
 \frac{\delta f'(r_0)+f_0''(r_0)\delta r_h}{f_0'(r_0)} .
 \label{hshift}
\end{align}
The first term is the direct radial-metric correction. The second includes both the change in the lapse derivative at fixed radius and the shift of its evaluation point. Equation \eqref{temperature_bumblebee} illustrates a recurring theme: asymptotic safety changes the radial dependence of gravitational couplings, while Lorentz violation changes the tensorial relation between the same radial coordinate and local observables.

\subsection{Kalb-Ramond black-hole ansatz}

For the KR sector the most general static spherical metric can be written as
\begin{align}
  \dd s^2=-A_C(r)\dd t^2+B_C(r)\dd r^2+r^2\dd\Omega^2.
\end{align}
A convenient phenomenological parameterization of the leading KR deformation is
\begin{align}
  A_C(r)=1-\frac{2MG(r)}{r}+\frac{Q_{\rm KR}^2(r)}{r^2}-\frac{\Lambda(r)r^2}{3},
  \label{KR_metric_A}
\end{align}
with
\begin{align}
  B_C(r)=\frac{1+\ell_C(r)}{A_C(r)}
\end{align}
as a radial ansatz. Here $Q_{\rm KR}^2$ is a coefficient of dimension length squared. The action does not fix its value, sign, or running through dimensional analysis. Neutral KR solutions can instead have a constant deformation of the lapse \cite{Yang2023,Liu2024}. Other choices of couplings and vacuum equations yield a coupling-dependent radial power~\cite{Lessa2020}. A microscopic interpretation of the charge-like coefficient requires a solution of both field equations. In the fixed-point regime the mass term again behaves like $r$ for the scale choice $k=\zeta/r$. The dimensionless charge-like parameter is $q(k)=k^2 Q_{\rm KR}^2(k)$. The two cases are
\begin{align}
 \frac{Q_{\rm KR}^2(r)}{r^2}\ \sim\
 \begin{cases}
 Q_0^2/r^2, & Q_{\rm KR}^2(r)\longrightarrow Q_0^2\ne0,\\[2pt]
 q_*/\zeta^2, & q(k)\longrightarrow q_*\ne0 .
 \end{cases}
\end{align}
The first case retains a dimensionful integration scale. In the second case the ratio has a finite limit, as it does if $Q_{\rm KR}^2\propto G_k$ at a gravitational fixed point. If $q(k)\to0$, the ratio vanishes. A bounded lapse term alone does not establish a regular center or ultraviolet completeness.

\emph{An exact neutral electric exterior.}
In the KR sector of Eq.~\eqref{KR_action}, take constant couplings, no matter, $\Lambda=0$ and a smooth electric vacuum with $H=V_C=V_{C,X}=V_{C,Y}=0$. The field equations then determine the radial deformation. Write $\dd s^2=h_{ab}\dd x^a\dd x^b+w^2\dd\Omega^2$, $h_{ab}\dd x^a\dd x^b=-J^2F\dd t^2+\dd r^2/F$, and $C_{tr}=eJ$, with $J>0$. The norm is $-2e^2=-c^2$ on shell. Let $\mathcal R_2$ be the curvature scalar of $h_{ab}$ and $R_\parallel=R^t{}_t+R^r{}_r$ the trace of the four-dimensional Ricci tensor in its $(t,r)$ plane. The invariants of Appendix~\ref{projectors} reduce to $\mathcal I_1=-e^2 R_\parallel$, $\mathcal I_2=-2e^2\mathcal R_2$, $\mathcal I_3=-2e^2 R$. Varying $e$ before imposing the vacuum gives
\begin{equation*}
 \xi_1 R_\parallel+2\xi_2\mathcal R_2+2\xi_3 R=0 .
 \tag{65a}\label{electric_constraint}
\end{equation*}
Define $u_E=1-2\xi_3 e^2$, $d_E=u_E-\xi_1 e^2$ and $a_E=d_E-2\xi_2 e^2$. Holding the on-shell constant $e$ fixed in the independent metric variation, integrating over the sphere and discarding a boundary term gives
\begin{equation*}
 S_{\rm rad}=\frac{4\pi}{2\kappa}\int\dd^2x\sqrt{-h}\,
 [a_E w^2\mathcal R_2+2d_E(\nabla w)^2+2u_E] .
 \tag{65b}\label{electric_action}
\end{equation*}
The difference and trace of the two base metric equations, evaluated in areal coordinates $w=r$ with $F>0$ and $a_E\ne0$, are
\begin{equation*}
 r\frac{J'}{J}=\nu,\qquad rF'+(1+\nu)F=\frac{u_E}{a_E},\qquad
 \nu=\frac{a_E-d_E}{a_E}. \tag{65c}\label{eelectric_radial}
\end{equation*}
If the lapse and inverse radial metric both approach finite positive constants at infinity, $J\propto r^\nu$ requires $\nu=0$. For $e\ne0$ this sets $\xi_2=0$. The second equation integrates to $F=F_\infty-2m/r$ with $F_\infty=u_E/a_E>0$ and constant $J=J_0$. Now $R_\parallel=0$, $\mathcal R_2=4m/r^3$ and $R=2(1-F_\infty)/r^2$. The electric equation requires $\xi_1\xi_3=0$. The angular metric equation from varying $w$ is satisfied as well. The other two-form components have zero curvature current on this electric ansatz, and the magnetic potential derivative vanishes because $V_{C,Y}=0$. The two possibilities are
\begin{equation*}
 F_\infty=
 \begin{cases}
 (1-\xi_1 c^2/2)^{-1}, & \xi_2=\xi_3=0,\\
 1, & \xi_1=\xi_2=0 .
 \end{cases} \tag{65d}\label{electric_branches}
\end{equation*}
The first case recovers the neutral Ricci-coupled solution of Ref.~\cite{Yang2023}; the second is Schwarzschild with a constant rescaling of the Einstein term. In either case the integration leaves no independent $1/r^2$ contribution on this branch. The restrictions follow from a smooth electric vacuum, a nondegenerate reduced metric action and the stated asymptotics. A nonzero potential derivative or other asymptotics change the radial equations or their boundary conditions.

The central curvature depends on the scale prescription and on the running cosmological term~\cite{KochSaueressig2014,Platania2019}. We examine the curvature of the specified ansatz. For a metric of the form
\begin{align}
  \dd s^2=-f(r)\dd t^2+\frac{\sigma(r)}{f(r)}\dd r^2+r^2\dd\Omega^2,
\end{align}
where $\sigma(r)=1+\ell(r)>0$, direct contraction of the Ricci tensor gives
\begin{align}
 R=-\frac{f''}{\sigma}-\frac{4f'}{\sigma r}+\frac{2}{r^2}\left(1-\frac f\sigma\right)+\frac{\sigma'}{\sigma^2}\left(\frac{f'}2+\frac{2f}{r}\right).
 \label{ricci_exact}
\end{align}
At fixed $f$, expansion to first order about $\sigma=1$ yields
\begin{align}
 \Delta R=\ell\left(f''+\frac{4f'}r+\frac{2f}{r^2}\right)
 +\ell'\left(\frac{f'}2+\frac{2f}{r}\right)+\cO(\ell^2),
 \label{ricci_linear}
\end{align}
where the remainder counts powers of the perturbation and its derivatives. There is no $\ell''$ term. For the classical branch \eqref{casana_solution}, $R=2\ell_B/[(1+\ell_B)r^2]$. Regularity also requires bounded orthonormal Riemann components. The angular component is $(1-f/\sigma)/r^2$ and the time-angular component is $f'/(2\sigma r)$. Thus a smooth static center with $f(0),\sigma(0)>0$ requires $f/\sigma=1+\cO(r^2)$ and $f'=\cO(r)$. Smooth even expansions $f=f_0+f_2r^2+\cdots$, $\sigma=f_0+\sigma_2r^2+\cdots$ with $f_0>0$ suffice. The linear mass term in the fixed-point substitution fails this test for $Mg_*\ne0$ unless other contributions cancel it. At fixed smooth $f$, an uncancelled term $\ell(r)-\ell_*\propto r^\theta$ with $0<\theta<2$ also makes the angular curvature diverge. The condition applies to the actual metric coefficients, including possible cancellations.

\section{Cosmological backgrounds and gravitational waves}\label{S6}

\subsection{Bumblebee cosmology}

An isotropic bumblebee cosmology can be constructed with a homogeneous timelike vector~\cite{CapeloParamos2015}. We take $b_\mu=(b(t),0,0,0)$ with $b_\mu b^\mu=-b^2$. The flat Friedmann-Lema\^itre-Robertson-Walker metric is
\begin{align}
  \dd s^2=-\dd t^2+a(t)^2\delta_{ij}\dd x^i\dd x^j.
\end{align}
For fixed couplings, $B_{\mu\nu}=0$ and a nonzero temporal component, Eq.~\eqref{B_eq} gives an independent background equation, namely
\begin{align}
 2V_B'=\frac{3\xi_B}{\kappa}(\dot H+H^2),\qquad H=\dot a/a .
 \label{flrw_vector}
\end{align}
At the smooth fixed-norm minimum $V_B=V_B'=0$ with $\xi_B b\ne0$, this requires $\ddot a=0$. With $\ell_B=\xi_B b^2$ and $b^2>0$ the magnitude of the timelike norm, the two independent metric components on this branch reduce to
\begin{align}
 3(1-\ell_B)H^2&=\kappa\rho+\Lambda,\label{eq:flrw_00}\\
 -(1-\ell_B)(2\dot H+3H^2)&=\kappa p-\Lambda. \label{eq:flrw_ii}
\end{align}
Together they require $\kappa(\rho+3p)=2\Lambda$. Thus a nonstatic expanding solution on this branch coasts. An accelerating background requires relaxing an assumption, for example by allowing $V_B'\ne0$ or a nonzero constraint multiplier. Substituting $k\sim H$ into these constant-coupling equations is a separate phenomenological prescription whose consistency with the Bianchi identity must be checked.

Retaining the generated scalar vertex changes the constant-coupling cosmological restriction. Define $\ell_{B0}=\xi_{B0}b^2$ and $P_t=1-\ell_{B0}$. The timelike vector variation at the same smooth minimum gives $\xi_B R^0{}_0+\xi_{B0}R=0$. The two metric equations (\ref{eq:flrw_00}) and (\ref{eq:flrw_ii}) acquire the common prefactor $P_t-\ell_B$ in place of $1-\ell_B$. The vector equation is
\begin{equation*}
 (\xi_B+2\xi_{B0})\dot H+(\xi_B+4\xi_{B0})H^2=0 .
 \tag{72a}\label{eq:extended_flrw}
\end{equation*}
When both displayed coupling combinations are nonzero, a nonstatic solution has $a\propto|t-t_0|^{(\xi_B+2\xi_{B0})/(\xi_B+4\xi_{B0})}$, with $\rho,p$ determined by the metric equations. For $\xi_B=-4\xi_{B0}\ne0$, constant $H$ is allowed. For $\xi_B=-2\xi_{B0}\ne0$, one obtains $H=0$. Setting $\xi_{B0}=0$ recovers the coasting solution of the Ricci-only theory when $\xi_B\ne0$. A fully isotropic KR background is more delicate.  A single two-form selects a spatial direction or plane.  Isotropy can be restored statistically, through a triad of two-forms, or through dual scalar dynamics in the gauge-invariant massless limit.  In a triad construction one arranges three equal-amplitude two-forms oriented along mutually orthogonal spatial planes~\cite{KoivistoMotaPitrou2009}.  With identical actions and amplitudes the summed background stress can be isotropic. Parity-odd signatures require corresponding interactions or a parity-breaking background.

\subsection{Running couplings in the early universe}

With a scale proportional to the Hubble rate, as considered in RG-improved cosmology~\cite{BonannoSaueressig2017}, the gravitational couplings in the fixed-point regime scale as
\begin{align}
  G(H)\simeq \frac{g_*}{\zeta_H^2 H^2},
  \qquad
  \Lambda(H)\simeq \lambda_*\zeta_H^2H^2,
\end{align}
where \rev{$k=\zeta_H H$ is a prescribed scale for an expanding background with $H>0$.}  LV curvature couplings scale as
\begin{align}
  \rev{\chi_A(H)\simeq\chi_A^*+\sum_I C_I v_{\chi_A}^{(I)}}\left(\frac{H}{H_0}\right)^{-\theta_I}.
\end{align}
Here, $H_0=k_0/\zeta_H$ and $v_{\chi_A}^{(I)}$ is the curvature-coordinate component of the eigenvector. Terms with $\operatorname{Re}\theta_I>0$ decay at large $H/H_0$ on the ultraviolet critical surface. Lorentz restoration or breaking depends on the tensor expectation values. A finite $\chi_A^*$ is compatible with a symmetric vacuum, and vanishing curvature couplings alone do not restore the symmetry. Whether this is allowed depends on its effect on anisotropy, gravitational waves, and matter dispersion relations. The requirement of a finite-dimensional critical surface is especially restrictive in cosmology.  A single fixed spatial tensor selects a preferred direction and can source shear, as illustrated by spatial bumblebee backgrounds in Bianchi I~\cite{MalufNeves2021Cosmology}. Its time evolution requires the background equations. A timelike vector preserves spatial rotations but must still satisfy Eq.~\eqref{flrw_vector} within the fixed-coupling branch.  Asymptotic safety does not remove this constraint and it sharpens it by linking the allowed early-time values to fixed-point data.

\subsection{Tensor perturbations}

Consider transverse-traceless perturbations $h_{ij}$ \rev{around an isotropic cosmological background. When the tensor sector decouples, a two-derivative quadratic action with scalar kinetic and gradient coefficients can be written as}
\begin{align}
  S_h^{(2)}=\frac{1}{8}\int \dd t\dd^3x\,a^3 M_*^2(t)
  \left[\dot h_{ij}\dot h_{ij}-c_T^2(t)\frac{\partial_k h_{ij}\partial_k h_{ij}}{a^2}
  +\mathcal{A}^{ijmn}(t)h_{ij}h_{mn}\right].
\end{align}

For the timelike fixed-norm bumblebee branch the two tensor polarizations can be evaluated directly. In a foliation normal to $B^\mu$, integration of $b^2R_{\mu\nu}n^\mu n^\nu$ by parts contributes $-b^2(K_{ij}K^{ij}-K^2)$ to the bulk action. The coefficient of the three-curvature is unchanged. For constant couplings, on shell and with minimally coupled matter without tensor anisotropic stress,
\begin{align}
 M_*^2=\frac{1-\ell_B}{\kappa},\qquad c_T^2=\frac{1}{1-\ell_B},\qquad
 \mathcal A^{ijmn}=0. \label{eq:tensor_speed}
\end{align}
For $G>0$ the tensor kinetic term is positive for $1-\ell_B>0$. The speed is isotropic, with $c_T-1=\ell_B/2+\cO(\ell_B^2)$ in units of the matter light speed, consistent with the timelike flat-background limit of bumblebee wave propagation~\cite{MalufEtAl2014,Liang2022}. Metric-affine bumblebee waves have been studied separately~\cite{AraujoFilho:2026oiy}. A single spatial KR vacuum can require direction- and polarization-dependent kinetic and gradient matrices as well as mixing with two-form fluctuations. Its speeds require a separate quadratic calculation.

For $\xi_{B0}\ne0$ the timelike fixed-norm scalar vertex multiplies the Einstein-Hilbert tensor kinetic and gradient terms by $P_t$, while the Ricci vertex adds $-\ell_B$ only to the kinetic coefficient. Thus
\begin{equation*}
 M_*^2=\frac{P_t-\ell_B}{\kappa},\qquad
 c_T^2=\frac{P_t}{P_t-\ell_B},\qquad P_t=1-\xi_{B0}b^2 .
 \tag{76a}\label{eq:extended_speed}
\end{equation*}
Positive tensor kinetic and gradient coefficients for $G>0$ require $P_t-\ell_B>0$ and $P_t>0$. The multimessenger time delay probes propagation relative to the matter light cone~\cite{Abbott2017}. Tests of frequency- and polarization-dependent propagation in the gravitational SME use complementary waveform information~\cite{KosteleckyMewes2016}. For minimally coupled photons, a nondispersive tensor speed and a timelike background effectively constant along the path, set $\delta=(c_T-c_\gamma)/c_\gamma$. The GW170817/GRB~170817A analysis gives $-3\times10^{-15}\lesssim\delta\lesssim7\times10^{-16}$ under its stated emission-delay assumptions \cite{Abbott2017}. Equation~\eqref{eq:extended_speed} then gives
\begin{equation*}
 \frac{\ell_B}{P_t}=1-(1+\delta)^{-2},\qquad
 -6\times10^{-15}\lesssim\frac{\ell_B}{P_t}\lesssim1.4\times10^{-15}.
 \tag{76b}\label{eq:gw_bound}
\end{equation*}
For $\xi_{B0}=0$ this is a direct bound on $\ell_B$. The interval applies to the timelike propagation coefficient over the observed path and frequency band. The spacelike vacuum of Eq.~\eqref{casana_solution} has a different tensor background.

In the present framework, this constraint is imposed on the endpoint of the RG trajectory, not necessarily on the ultraviolet fixed point.  A viable trajectory can have nontrivial high-energy LV structure if the flow suppresses the relevant propagation coefficients before the scales probed by multimessenger observations.  Conversely, if a LV speed coefficient is irrelevant and predicted to be too large in the infrared, the truncation or the fixed point is ruled out phenomenologically.

\section{Phenomenological interpretation}\label{S7}

This section explores some phenomenological aspects. Firstly, let us discuss
Low-energy coefficients as coordinates on an RG trajectory. These LV coefficients are often written as small constants.  In the present approach they are endpoints of running quantities.  The relation may be summarized as $\left(s^{\mu\nu},t^{\kappa\lambda\mu\nu}\right)_{\rm obs}
=\mathcal{F}\left(g_*,\lambda_*,\rev{\chi_A^*,\tilde b_*^2,\tilde c_*^2,\theta_I,C_I};k_{\rm cross},\text{vacuum orientation}\right)$, which
presupposes the full trajectory, threshold functions and matching to the matter frame. Here $C_I$ are the amplitudes of relevant deformations, and $k_{\rm cross}$ is the scale at which the trajectory leaves the fixed-point regime.  This expression is schematic, but it captures the conceptual shift.  Lorentz violation is no longer an arbitrary deformation added to classical gravity; it is part of the ultraviolet completion problem. The most conservative scenario is UV restoration. One sufficient choice, with vanishing tensor expectation values, is $\chi_A^*=0$ and $\tilde b_*^2=\tilde c_*^2=0$,
and Lorentz violation is generated only by infrared symmetry breaking. Nonzero $\chi_A^*$ also permit an unbroken vacuum. For null configurations a vanishing scalar norm by itself does not imply a vanishing tensor. This resembles ordinary spontaneous symmetry breaking in particle physics: the high-energy fixed point is symmetric, while the low-energy vacuum is not.  The opposite scenario is UV Lorentz breaking, in which the fixed point itself contains nonzero tensor order parameters.  This is more exotic but not logically excluded, because observer covariance remains intact.  The phenomenological challenge is then to avoid excessive anisotropy and matter-sector Lorentz violation.

The next point involves black hole observables. For the bumblebee Schwarzschild-like branch, weak-field observables depend on $\ell_B$.  Light deflection, time delay, and perihelion precession receive corrections because the radial proper distance differs from the Schwarzschild one.  \rev{For this radial branch, the Cassini Shapiro-delay analysis of Ref.~\cite{Casana2018} reports sensitivity to $\ell_B$ at the $10^{-13}$ level.}  In an asymptotically safe setting these bounds restrict the infrared value $\ell_B(k\to0)$ or, more precisely, the value at the length scale of the experiment.

KR deformations have been tested with models of rotating black-hole shadows~\cite{Zubair2023} and charged black-hole lensing and photon dynamics~\cite{Sucu2025}. For the spherical ansatz used here, the orbital conditions depend on its lapse and the stability also probes the radial metric.  \rev{For minimally coupled light following null geodesics of Eq.~\eqref{KR_metric_A}, a circular orbit in the static exterior satisfies}
\begin{align}
  r_{\rm ph}A_C'(r_{\rm ph})-2A_C(r_{\rm ph})=0.
\end{align}
\rev{For constant couplings and $\Lambda=0$ the outer solution is}
\begin{align}
  r_{\rm ph}=\frac12\left(3MG+\sqrt{9M^2G^2-8Q_{\rm KR}^2}\right).
\end{align}
\rev{This is an unstable photon sphere when it lies in the static exterior and $(A_C/r^2)^{\prime\prime}<0$. The two roots merge at $9M^2G^2=8Q_{\rm KR}^2$. Running couplings modify the orbit equation as follows.}
\begin{align}
 rA_C'-2A_C=-2+\frac{6MG}{r}-2MG'-\frac{4Q_{\rm KR}^2}{r^2}
      +\frac{(Q_{\rm KR}^2)'}{r}-\frac{r^3}{3}\Lambda'=0 .
\end{align}
Imaging could constrain such a profile if the crossover occurs on the scale of the observed orbits and other model parameters are independently constrained.
For the exact branch in Eq.~\eqref{electric_branches} normalize the Killing time by $T=J_0\sqrt{F_\infty}\,t$ and define $\mu=m/F_\infty$. The radial bumblebee solution has the same areal-coordinate metric with $\mu=MG$,
\begin{equation*}
 \begin{gathered}
 \dd s^2=-A\,\dd T^2+\frac{\sigma}{A}\dd r^2+r^2\dd\Omega^2,\qquad
 A=1-\frac{2\mu}{r},\\[2pt]
 \sigma=\begin{cases}
  1+\xi_B b^2 & \text{(radial bumblebee)},\\
  1-\xi_1 c^2/2 & \text{(electric Ricci-coupled KR)} .
 \end{cases}\end{gathered} \tag{81a}\label{eq:shared_metric}
\end{equation*}
Here $\mu>0$, $\sigma>0$ and a timelike circular orbit gives $r^3\Omega_{\rm circ}^2=\mu$. This defines a common mass scale even for an asymptotic solid-angle defect or excess. For light minimally coupled to the metric, $(\dd r/\dd v)^2=(E^2-L^2A/r^2)/\sigma$ with affine parameter $v$. The maximum of $A/r^2$ and its second derivative determine the circular photon orbit and its instability~\cite{Cardoso2009}. Together with the surface gravity, these give the following results in normalized time and units $\hbar=c=k_{\rm B}=1$
\begin{equation*}
 \begin{aligned}
 r_h&=2\mu,& r_{\rm ph}&=3\mu,& b_{\rm crit}&=3\sqrt3\,\mu,\\
 \Omega_{\rm ph}&=\frac{1}{3\sqrt3\,\mu},&
 \gamma_{\rm ph}&=\frac{\Omega_{\rm ph}}{\sqrt\sigma},&
 T_H&=\frac{1}{8\pi\mu\sqrt\sigma}.
 \end{aligned} \tag{81b}\label{eq:exact_observables}
\end{equation*}
At fixed orbital mass the critical impact parameter is insensitive to $\sigma$. The coordinate-time instability rate satisfies $\gamma_{\rm ph}/\Omega_{\rm ph}=8\pi\mu T_H=\sigma^{-1/2}$. These metric observables coincide between the two sectors when $\mu$ and $\sigma$ coincide. A prediction for gravitational ringdown requires the coupled field perturbations. The link between geodesic instability and eikonal quasinormal modes depends on the perturbation equations~\cite{Cardoso2009,KonoplyaStuchlik2017}.

The last aspect is matter couplings and naturalness. Even if Lorentz violation is introduced only in the gravitational tensor sector, loops can transmit it to matter.  This radiative transmission raises a naturalness question when matter-sector bounds are stronger than the gravitational bounds~\cite{Collins2004,PospelovShang2012,EichhornPlataniaSchiffer2020}.  Spontaneous breaking helps because Nambu-Goldstone modes and gauge symmetries can protect some combinations, but it does not automatically suppress all induced operators. Asymptotic safety changes the question.  Matter LV operators should be included in the full theory space, and their relevance or irrelevance should be determined at the joint fixed point.  If matter Lorentz violation is irrelevant, the smallness of the observed coefficients can be a prediction.  If it is relevant, the small values are boundary conditions that must be chosen.  In either case, the gravitational-only truncation used in this article is only a first step.  A realistic model must include photons, fermions, and Standard-Model Extension operators generated by the tensor vacua.

\section{Conclusion}\label{S8}

In this work, we analyzed Lorentz-violating  bumblebee and Kalb-Ramond gravity within the asymptotic safety framework. Both models are generally covariant at the microscopic level. Nonzero tensor vacuum values select preferred directions or planes through spontaneous symmetry breaking, consistently with the geometric identities of gravity. The effective average action includes running Newton and cosmological couplings, tensor kinetic terms, symmetry-breaking potentials, and leading nonminimal curvature operators. The reference gauge trace yields $g_*\simeq0.677408$ and $\lambda_*\simeq0.101863$ when the cosmological threshold is retained. The positive-mass calculation determines the sources and linear mixing of both vector and all three two-form curvature operators. At second order in the quartic couplings, propagation through the algebraic sector generates $(A_2,\star A_2)^2$ even if its initial coefficient vanishes. Therefore, the two-invariant potential and the $B^2R$ vertex are needed to capture these one-loop matter contributions.

The stability analysis gives local conditions for the persistence of a joint fixed point. The tensor critical exponents and the relevance of the curvature directions depend on the coupled flow, whose determination requires the mixed traces. The running couplings affect black-hole and cosmological observables. The neutral electric exterior admits Ricci-deformed and Schwarzschild branches [Eq.~\eqref{electric_branches}]. The orbital mass fixes the critical impact parameter, while the photon-orbit instability rate and Hawking temperature also depend on the radial deformation. For $k=\zeta/r$, the fixed-point substitution softens the mass term but does not ensure central regularity. In cosmology, a timelike bumblebee vacuum preserves isotropy. At its smooth minimum, the Ricci-only model imposes $\ddot a=0$, while the induced scalar vertex yields the power-law or exceptional branches of Eq.~\eqref{eq:extended_flrw}. Isotropic KR configurations require a dual description, a triad, or averaging. Gravitational-wave propagation and matter-sector naturalness constrain viable RG trajectories.

The bumblebee vacuum selects one direction, its leading nonminimal coupling projects onto $R_{\mu\nu}$, and its usual static solution has a single radial deformation parameter. Its main complications are the Nambu-Goldstone modes, the potential constraint, and the curvature restrictions imposed by the vector equation. A simple KR two-form selects one plane, while a general two-form can involve two. The KR sector admits two invariants and a direct Riemann coupling. Its curvature operators can produce distinct radial deformations. The free, minimally coupled two-form has a reducible gauge symmetry, and the potential changes the constraint structure. Moreover, the bumblebee sector provides a starting point for a full FRG calculation. Off-shell backgrounds with independently variable traceless Ricci curvature, or fluctuation vertices, can distinguish the vector curvature operators. On a nonflat maximally symmetric background, $B^\mu B^\nu R_{\mu\nu}=B^2R/4$, and the integrability condition $R^\rho{}_{\sigma\mu\nu}B^\sigma=0$ excludes a nonzero parallel vector. The corresponding calculation for a broken KR vacuum requires the constrained metric-two-form trace with the mixed block in Eq.~\eqref{broken_mixed_hessian}. Covariance also allows mixed operators such as $B_\mu C^{\mu\alpha}C_{\nu\alpha}B^\nu$ and $B^\mu B^\nu C_{\mu\alpha}C_\nu{}^\alpha R$. These operators are allowed even at vanishing tensor expectation values and may affect fixed-point stability if generated along the flow.

Whether the UV fixed point is symmetric or has finite tensor vacuum values remains open. The projected beta functions cover both possibilities. A broken fixed point requires tracking the running potential minima and evaluating the mixed metric-tensor Hessian with its constrained modes. The matter flows in Eqs.~\eqref{quartic_flow} and \eqref{curvature_mixing} and the flat-background Hessian blocks in Eqs.~\eqref{broken_potential_hessian} and \eqref{broken_mixed_hessian} provide inputs for this calculation.

\section*{Acknowledgment}

This work was supported in part by the São Paulo Research Foundation (FAPESP) through the grants  2025/05176-7 (F. C. E. Lima), and by the National Council for Scientific and Technological Development (CNPq) with grant 151845/2025-5 (F. M. Belchior).

\section*{Conflicts of interest/Competing interest}

The authors declared that there is no conflict of interest in this manuscript. 

\section*{Data availability}

No data was used for the research described in this article.

\appendix

\section{Mass dimensions and dimensionless couplings and projectors for two-form curvature couplings}\label{projectors}

In four spacetime dimensions, the action is dimensionless and the Lagrangian density has mass dimension four.  We will use \rev{$[\partial_\mu]=1$}, $[R]=2$, and $[G]=-2$. For canonical kinetic terms, $[B_\mu]=1$, $[C_{\mu\nu}]=1$, and
$[H_{\lambda\mu\nu}]=2$. The coupling $\bar\xi_B$ in $\frac{1}{16\pi G}\bar\xi_B B^\mu B^\nu R_{\mu\nu}$ therefore has dimension $-2$. The scalar vector-curvature coupling $\bar\xi_{B0}$ has the same dimension. The same is true for $\bar\xi_1$, $\bar\xi_2$, and $\bar\xi_3$ in the KR sector.  The dimensionless FRG couplings are $\chi_A=k^2\bar\xi_A$. In unrescaled field coordinates the potential coefficients are $\tilde\lambda_{B,n}=k^{2n-4}\lambda_{B,n}$ and $\tilde\lambda_{C,mn}=k^{2(m+n)-4}\lambda_{C,mn}$.  After the fields acquire vacuum values, the infrared combinations $\ell_A=\bar\xi_A v_A^2$ are dimensionless.  One must not confuse $\chi_A$ with $\ell_A$; for nonzero $\chi_A$ equality requires $v_A^2/k^2=1$. The quartic bumblebee potential $V_B=\frac{\lambda_B}{2}(B^2-b^2)^2$
contains a dimensionless $\lambda_B$ and an order parameter $b^2$ of dimension two. The potential curvature in a norm-changing direction defines the scale
$m_{B,\mathrm{pot}}^2\sim \lambda_B b^2/Z_B$. A propagating pole mass requires the constrained kinetic operator. For a smooth two-form norm potential the same order estimate holds with $b^2$ replaced by $c^2$ and with the appropriate projection onto the radial mode in the space of antisymmetric tensors. The two-form curvature operators can be projected by defining the symmetric tensor $P_{\mu\nu}=C_{\mu\alpha}C_\nu{}^\alpha$ and the four-index tensor
$Q^{\mu\nu\alpha\beta}=C^{\mu\nu}C^{\alpha\beta}$. Then
\begin{align}
\rev{\mathcal I_1}=P^{\mu\nu}R_{\mu\nu},\\
\rev{\mathcal I_2}=Q^{\mu\nu\alpha\beta}R_{\mu\nu\alpha\beta}.
\end{align}
Here, $\mathcal I_i$ denotes the invariant without its action coefficient, so $\mathcal O_{C,i}=\xi_i\mathcal I_i/(2\kappa)$. Pair exchange is automatic for $Q$, and its totally antisymmetric part drops out by the algebraic Bianchi identity. Decomposition into the Weyl tensor $W_{\mu\nu\alpha\beta}$, the Ricci tensor and the scalar gives
\begin{align}
 \mathcal I_2=Q^{\mu\nu\alpha\beta}W_{\mu\nu\alpha\beta}
 +2 P^{\mu\nu}R_{\mu\nu}-\tfrac13 C_{\mu\nu}C^{\mu\nu}R .
 \label{weyl_decomp}
\end{align}
On a maximally symmetric background, one has
\begin{align}
  R_{\mu\nu\alpha\beta}=\frac{R}{12}(g_{\mu\alpha}g_{\nu\beta}-g_{\mu\beta}g_{\nu\alpha}),
\end{align}
so
\begin{align}
  C^{\mu\nu}C^{\alpha\beta}R_{\mu\nu\alpha\beta}=\frac{R}{6}C_{\mu\nu}C^{\mu\nu}.
\end{align}
\rev{The Ricci contraction also reduces to $\mathcal I_1=RC^2/4$. With $\mathcal I_3=RC^2$ only $\xi_1/4+\xi_2/6+\xi_3$ is accessible on these backgrounds.}  A complete projection of $\xi_2$ therefore requires less symmetric backgrounds, for example products of constant-curvature spaces or weakly anisotropic geometries.
For an explicit local projection take $S^2(K)\times\mathbb R^2$, with $K>0$ the Gaussian curvature of the sphere. In an orthonormal frame $R_{1212}=K$, $R_{11}=R_{22}=K$ and $R=2K$. Turn on, in turn, just one independent two-form component $C_{ij}=v$ at the projection point. Denote by $L_{ij}$ the value of $\sum_a\xi_a\mathcal I_a/(Kv^2)$ for that probe. Direct contraction gives
\begin{align}
 \begin{pmatrix}L_{12}\\L_{34}\\L_{13}\end{pmatrix}
 =\begin{pmatrix}2&4&4\\0&0&4\\1&0&4\end{pmatrix}
 \begin{pmatrix}\xi_1\\\xi_2\\\xi_3\end{pmatrix},\qquad
 \begin{aligned}
 \xi_1&=L_{13}-L_{34},\\
 \xi_2&=(L_{12}-2L_{13}+L_{34})/4,\\
 \xi_3&=L_{34}/4 .
 \end{aligned} \label{three_projectors}
\end{align}
The determinant is $16$. The mixed $13$ probe specifies a local field value. An integrated flow projection must also separate derivative operators in a fixed integration-by-parts basis; the mixed two-form need not extend to a globally parallel field. Equation~\eqref{three_projectors} resolves all three algebraic vertices once their local trace coefficients are available.
For the quartic insertion with zero initial curvature vertices, the coincident heat kernel of the coexact Hodge Laplacian resolves the separate sources. Write its diagonal entry for a unit probe $I$ as $(4\pi\tau)^{-2}[a_{0,I}+\tau K b_I+o(\tau)]$. Let $H_S(\tau)$ and $H_f(\tau)$ be the scalar heat kernels per unit area on the sphere and flat plane. Then $H_S=(4\pi\tau)^{-1}(1+K\tau/3+\cdots)$ and $H_f=(4\pi\tau)^{-1}$. A two-form in the sphere volume direction $12$ acquires a factor $z_f/(z_S+z_f)$ in the diagonal coexact projector, where $z_S,z_f$ are the scalar spectral values on the two factors. The complementary direction $34$ acquires $z_S/(z_S+z_f)$. It follows that
\begin{align}
 H^\perp_{12}(\tau)=\int_\tau^\infty H_S(t)[-H_f'(t)]\,\dd t,\qquad
 H^\perp_{34}=H_SH_f-H^\perp_{12},\qquad
 H^\perp_{13}=\tfrac12 H_{13}.
 \label{product_heat}
\end{align}
The last equality follows from Hodge duality between exact and coexact two-forms and rotations within each factor. The full mixed component has Weitzenb\"ock endomorphism $K$. For a single vector component, the exact heat entries in the spherical and flat directions are $H^\perp_{34}/2$ and $H^\perp_{12}/2$, respectively, by differentiating scalar modes. Subtracting them from the full vector heat entries gives
\begin{align}
 \begin{aligned}
 p=1:\quad &(b_1,b_3)=(-2/3,1/6),&&a_{0,I}=3/4,\\
 p=2:\quad &(b_{12},b_{34},b_{13})=(1/3,0,-1/3),&&a_{0,I}=1/2 .
 \end{aligned} \label{product_coeff}
\end{align}
Summing with multiplicities gives $\sum_I b_I=-1$ in each sector, as required by $a_R^\perp R=-R/2=-K$. At order $h_p A_p^2$, cyclicity puts the local potential Hessian at coincidence, so no derivatives of the probe enter. Differentiating the regulated trace as in Eq.~\eqref{curvature_source}, the coefficient of $Kv^2$ for a unit-direction probe of amplitude $v$ is $q_p(1-2b_I)$. For vector probes the two rows in the $(\zeta_B,\zeta_{B0})$ basis are $(1,2)$ and $(0,2)$; for the two-form use Eq.~\eqref{three_projectors}. Inverting these two systems gives Eq.~\eqref{resolved_sources}.

\emph{Gauge trace at curvature-squared order.}
For $\Delta=-\nabla^2+\mathcal E$, write the local heat kernel density as $(4\pi u)^{-2}[a_0+u a_R R+u^2 a_4+\cdots]$. With $\Omega_{\mu\nu}=[\nabla_\mu,\nabla_\nu]$, the bulk coefficient, modulo total derivatives, is \cite{Vassilevich2003}
\begin{align}
 360a_4=d_p(5R^2-2R_{\mu\nu}^2+2R_{\mu\nu\rho\sigma}^2)
 -60R\,\mathrm{tr}\mathcal E+180\,\mathrm{tr}\mathcal E^2+
 30\,\mathrm{tr}(\Omega_{\mu\nu}\Omega^{\mu\nu}).
 \label{eq:fourth_heat}
\end{align}
Squared tensors denote complete metric contractions. For the one-form, $\mathcal E=\mathrm{Ric}$ and $\mathrm{tr}\,\Omega^2=-R_{\mu\nu\rho\sigma}^2$. On the two-form, $\mathrm{tr}\,\mathcal E=2R$, $\mathrm{tr}\,\mathcal E^2=R^2-2R_{\mu\nu}^2+R_{\mu\nu\rho\sigma}^2$ and $\mathrm{tr}\,\Omega^2=-2R_{\mu\nu\rho\sigma}^2$. Substituting in Eq.~\eqref{eq:fourth_heat} gives the coefficient triples of $(R^2,R_{\mu\nu}^2,R_{\mu\nu\rho\sigma}^2)$ in $360a_{4,p}$,
\[
 p=0:\ (5,-2,2),\qquad p=1:\ (-40,172,-22),\qquad p=2:\ (90,-372,132).
\]
With $Q_0[W]=W(0)=2$, Eq.~\eqref{gauge_trace} selects $a_{4,2}-a_{4,1}+a_{4,0}$. In terms of $E_4=R_{\mu\nu\rho\sigma}^2-4R_{\mu\nu}^2+R^2$ and $W^2=W_{\mu\nu\rho\sigma}W^{\mu\nu\rho\sigma}$ the result is
\begin{align}
 \left.\partial_t\mathcal L_{\rm mat}\right|_{\partial^4}
 =\frac1{(4\pi)^2}\left(\frac{13}{120}W^2+\frac{13}{40}E_4+\frac1{72}R^2\right).
 \label{gauge_curvature_squared}
\end{align}
Here, the local heat coefficients use unprimed Hodge traces. Replacing the gauge two-form by a real minimally coupled scalar gives an Euler-density difference $a_{4,2}-2a_{4,1}+2a_{4,0}=E_4/2$. On a closed oriented four-manifold the integrated flow difference is $\int\sqrt g\,E_4/(32\pi^2)=\chi(\mathcal M)$. If all harmonic modes are removed from both gauge determinants and the scalar determinant, the alternating sum of their positive spectra vanishes. The zero-mode convention thus matters at this order, as in the quantum comparison of dual gauge forms~\cite{DuffVanNieuwenhuizen1980,Bastianelli2005}. The volume and Einstein terms in Eq.~\eqref{gauge_matching} are unaffected.

\emph{Angular contractions at fourth order in the probe.}
For $n$ uniform on $S^3$, $\langle n_i n_j\rangle=\delta_{ij}/4$ and $\langle n_i n_j n_k n_l\rangle=(\delta_{ij}\delta_{kl}+\delta_{ik}\delta_{jl}+\delta_{il}\delta_{jk})/24$. In the two-form case use the transverse three-vectors $u=P A$, $v=P\star A$ and set $x=u^2$, $y=v^2$. Hodge duality interchanges $P$ and $Q$, so $x+y=\rho$, $u\cdot v=\upsilon/2$. For $A=a\,e^{12}+b\,e^{34}$ the variable $s=n_1^2+n_2^2$ is uniform on $[0,1]$. Since $y=a^2s+b^2(1-s)$, direct integration gives
\begin{align}
 \langle x\rangle=\langle y\rangle=\frac\rho2,\qquad
 \langle x^2\rangle=\langle y^2\rangle=\frac{\rho^2}3-\frac{\upsilon^2}{12},\qquad
 \langle xy\rangle=\frac{\rho^2}6+\frac{\upsilon^2}{12}.
 \label{quartic_angles}
\end{align}
Identifying the exact fiber with the coexact one by $\star$, Eq.~\eqref{quartic_hessians} gives $U_{PP}=h\rho\mathbf1+2h uu^{\sf T}+2jvv^{\sf T}$ and $U_{PQ}=2huv^{\sf T}+j(\upsilon\mathbf1+2vu^{\sf T})$. In particular $\mathrm{tr}(U_{PQ}U_{QP})=4(h^2+j^2)xy+(4hj+5j^2)\upsilon^2$. Set $\mathcal A=\langle\mathrm{tr}(P U^2)\rangle$, $\mathcal B=\langle\mathrm{tr}(P U Q U)\rangle$. The resulting coefficients are
\begin{align}
 \begin{array}{c|cc}
 & [\rho^2] & [\upsilon^2] \\ \hline
 \mathcal A & 7h^2+2hj+2j^2 & 6hj+5j^2\\
 \mathcal B & 2(h^2+j^2)/3 & (h^2+12hj+16j^2)/3 .
 \end{array}\label{angular_table}
\end{align}
Here $[\rho^2]$ and $[\upsilon^2]$ denote the coefficients of the indicated polynomials. Multiplying $\mathcal A+\mathcal B/w_2$ by $2\vartheta_2^3/\mathcal N$ gives the two quartic beta functions in Eq.~\eqref{quartic_flow}. The constant-field trace also admits a finite-amplitude check. At a scale where the input potential depends only on $\rho$, write $M^2=2V'(\rho)>0$, $c=4V''(\rho)$, $t_T=(k^2+M^2)^{-1}$ and $t_L=M^{-2}$. For $x=(A,PA)$ the rank-one inverse formula with Hessian $M^2\mathbf1+cAA^{\sf T}$ gives
\begin{align}
 \partial_t V=\frac{k^6}{2\mathcal N}
 \left[3t_T-c\,t_T^2\left\langle\frac{x}{b_0+b_1x}\right\rangle\right],
 \qquad b_0=1+c t_L\rho,\quad b_1=c(t_T-t_L).
 \label{finite_form_trace}
\end{align}
For a two-form, $x$ is uniform between $x_\pm=(\rho\pm\sqrt{\rho^2-\upsilon^2})/2$. With $b_0+b_1x>0$ on that interval the angular integral is elementary,
\[
 \left\langle\frac{x}{b_0+b_1x}\right\rangle=
 \frac1{b_1}\left[1-\frac{b_0}{b_1(x_+-x_-)}
 \ln\frac{b_0+b_1x_+}{b_0+b_1x_-}\right].
\]
For a self-dual or anti-self-dual probe $x_+=x_-=\rho/2$, and the average is $(\rho/2)/(b_0+b_1\rho/2)$. For $b_1=0$ the two-form average is $\rho/(2b_0)$. For a vector, $x=\rho[1-(n\cdot\hat A)^2]$. The angular measure gives $\langle(b_0+b_1x)^{-1}\rangle=2/[b_0+b_1\rho+\sqrt{b_0(b_0+b_1\rho)}]$ for positive denominators. The identity $x/(b_0+b_1x)=[1-b_0/(b_0+b_1x)]/b_1$ then supplies the vector result, with its continuous limit for $b_1=0$. Equation~\eqref{finite_form_trace} evaluates the flow at the specified input potential. Its two-form dependence on $\upsilon^2$ explains why subsequent scales require both invariants.

\emph{Projection with an existing curvature vertex.}
For a symmetric vector-fiber pair $U,K_R$, the same moments give $\langle\mathrm{tr}(P U K_R)\rangle=3\,\mathrm{tr}(UK_R)/4$. The second contraction is
\begin{align}
 \langle\mathrm{tr}(P U Q K_R)\rangle=
 \frac{1}{6}\mathrm{tr}(U K_R)-\frac{1}{24}\mathrm{tr}(U)\mathrm{tr}(K_R).
 \label{mixed_vector_moment}
\end{align}
For $K_R=2r_{1S}S$ the two averages are $3h_1r_{1S} A^\mu S_{\mu\nu}A^\nu$ and $(2/3)h_1r_{1S} A^\mu S_{\mu\nu}A^\nu$. For $K_R\propto\mathbf1$ the second average vanishes. These contractions give the first two slopes of Eq.~\eqref{curvature_mixing}.

For a two-form on $S^2(K)\times\mathbb R^2$, $K_R=2K\,\mathrm{diag}(L_{12},L_{13},L_{13},L_{13},L_{13},L_{34})$ in the ordered basis $(12,13,14,23,24,34)$, where $L_{ij}$ is obtained using the canonical $\zeta_a$ in Eq.~\eqref{three_projectors}. For a probe in plane $I$ the single-insertion source per $K v^2$ is now $\vartheta_2^2[h(1-2b_I)-2j b_{\star I}]/\mathcal N$ by Eq.~\eqref{product_coeff}. The three sources in the original $(\zeta_1,\zeta_2,\zeta_3)$ basis, in units of $\vartheta_2^2/\mathcal N$, are consequently $h(2/3,-1/2,1/4)+j(4/3,-1/2,-1/6)$. To reproduce the slopes, insert the same diagonal $K_R$ in Eq.~\eqref{curvature_mixed_insertion} with $Q=n\wedge\iota_n$, use the second and fourth angular moments above, and invert the three probe equations. For example, for the Weyl vertex alone $(\zeta_1,\zeta_2,\zeta_3)=(-2,1,1/3)r_{2W}$. The diagonal Hessian in units of $K r_{2W}$ has entries $(8,-4,-4,-4,-4,8)/3$. For a $12$ probe with unit norm the two mixed averages in the same units are $8(h+j)/3$ and $4(h+j)/3$, giving the factor $(h+j)(2+1/w_2)$ multiplying $r_{2W}$ in the Weyl projection.

\bibliography{references}
\end{document}